\documentclass[aps, prl, twocolumn, superscriptaddress, floatfix, preprintnumbers, 11pts]{revtex4-2}

\usepackage{orcidlink}
\usepackage{graphicx}
\usepackage{xcolor}
\usepackage{amsmath,amsfonts,amssymb}
\usepackage{bm}
\usepackage{hyperref}
\usepackage[normalem]{ulem}
\usepackage{xspace}
\usepackage[capitalize]{cleveref}
\hypersetup{
    pdfnewwindow=true,
    colorlinks=true,
    linkcolor=violet,
    citecolor=violet,
    filecolor=violet,
    urlcolor=violet
}

\graphicspath{{./figures/}}

\definecolor{lwpink}{RGB}{225,50,140}
\newif\ifnotes 
\notestrue
\ifnotes
\newcommand{\lw}[1]{{\color{orange!80!black}\textsf{\small[LW: #1]}}}
\newcommand{\mh}[1]{{\color{blue}\textsf{\small[MH: #1]}}}
\newcommand{\mhdel}{\bgroup\markoverwith{\textcolor{blue}{\rule[0.5ex]{2pt}{0.6pt}}}\ULon}   
\newcommand{\Scomm}[1]{{\color{magenta}\textsf{\small[\textbf{SMB}: #1]}}}  
\newcommand{\lwdel}{\bgroup\markoverwith{\textcolor{lwpink}{\rule[0.5ex]{2pt}{0.6pt}}}\ULon}   
\else
\newcommand{\lw}[1]{\ignorespaces}
\newcommand{\mh}[1]{\ignorespaces}
\newcommand{\mhdel}[1]{\ignorespaces}
\newcommand{\Scomm}[1]{\ignorespaces}

\newcommand{\lwdel}[1]{\ignorespaces}
\fi

\newif\ifprd
\ifprd
\newcommand{\newsection}[1]{\section{#1}}
\newcommand{\newsubsection}[1]{\subsection{#1}}
\newcommand{\citeEM}{\hyperref[app:appendix]{Appendix}\xspace}
\else
\newcommand{\newsection}[1]{\textbf{\textit{#1.---}}}
\newcommand{\newsubsection}[1]{\textbf{\textit{#1.---}}}
\newcommand{\citeEM}{E.M.\xspace}
\fi

\newcommand{\SK}{Super-Kamiokande\xspace}
\newcommand{\tauB}{\tau/B}
\newcommand{\Nb}{N_{\rm b}}

\newcommand{\mev}{\,{\rm MeV}}
\newcommand{\kt}{\,{\rm kton}}
\newcommand{\yr}{\,{\rm yr}}
\newcommand{\m}{\,{\rm m}}

\newcommand{\Hz}{\,{\rm Hz}}
\newcommand{\Kforty}{$^{40}$K\xspace}

\begin{document}

\preprint{FERMILAB-PUB-26-0819-PPD}

\title{Towards Inclusive Nucleon and Dinucleon Decay Searches 
       with Neutrino Telescopes}

\author{Matheus Hostert \orcidlink{0000-0002-9584-8877}}
\email{matheus-hostert@uiowa.edu}
\affiliation{Department of Physics and Astronomy, \href{https://ror.org/036jqmy94}{University of Iowa}, Iowa City, IA 52242, USA}

\author{Stephan A.\ Meighen-Berger \orcidlink{0000-0001-6579-2000}}
\email{stephan-meighen-berger@uiowa.edu}
\affiliation{Department of Physics and Astronomy, \href{https://ror.org/036jqmy94}{University of Iowa}, Iowa City, IA 52242, USA}

\author{Linyan Wan \orcidlink{0000-0001-5524-6137}}
\email{lwan@fnal.gov}
\affiliation{%
  \href{https://ror.org/020hgte69}{Fermilab}, P.O. Box 500, Batavia, Illinois 60510, USA
}%

\date{\today}

\begin{abstract}
Optical modules with many photomultipliers are becoming standard in the next generation of neutrino telescopes. We argue that each such module can act as a standalone detector for nucleon decay signals from within a few meters, and that thousands of these modules, as deployed in neutrino telescopes, add up to a target mass comparable to the largest underground neutrino detectors. Because the light from the GeV signals is detected without reconstructing the final state, this method is naturally an inclusive search for baryon number violation and related signals. We find that nucleon decays light more of a module's photomultipliers than ambient radioactivity, and with a comprehensive background simulation of this and other backgrounds, we find sensitivities to nucleon lifetimes of up to $10^{33}$~years in ten years, above the existing limits for many decay modes. Realizing this potential requires dedicated work on muon vetoes, triggering, and optical modeling but, if successful, could open a new frontier for rare-event searches at low energies.
\end{abstract}

\maketitle

\newsection{Introduction}
The stability of matter is one of the key questions in particle physics.
In the Standard Model (SM), baryon number $B$ is an accidental symmetry~\cite{Weinberg:1979sa, Wilczek:1979hc} that is conserved perturbatively~\cite{tHooft:1976rip, Klinkhamer:1984di, Kuzmin:1985mm}, making the proton stable.
There are good reasons to expect that $B$ is violated in nature beyond the non-perturbative effects in the SM.
A dynamical origin of the matter-antimatter asymmetry of the Universe requires baryon-number violation (BNV), even if not necessarily nucleon decay~\cite{Sakharov:1967dj, Riotto:1999yt, Dine:2003ax, Canetti:2012zc}.
In addition, grand unified theories, which embed the SM gauge group in a larger group such as SU$(5)$, typically contain heavy bosons that couple to both quarks and lepton, mediating nucleon decays such as $p \to e^+\pi^0$~\cite{Georgi:1974sy,Pati:1974yy,Langacker:1980js}.
Nucleons can also decay in pairs or neutrons can oscillate into antineutrons if $B$ is violated by two units~\cite{Kuzmin:1970nx, Mohapatra:1980qe, Babu:2006xc, Arnold:2012sd, Phillips:2014fgb, Gardner:2018azu,iBeneito:2025mfq,BasiBeneito:2026feb}.
Observing nucleon decay would establish BNV and probe new physics at scales as high as $10^{16}$~GeV, far above the energies of any conceivable accelerator.

\begin{figure}[b]
  \centering
  \includegraphics[width=\columnwidth]{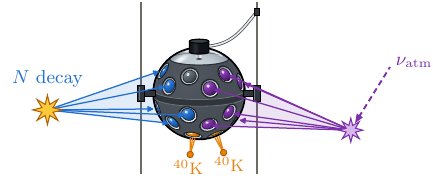}
  \caption{%
    A nucleon decay a few meters from a multi-PMT module produces Cherenkov light (blue) on many of its PMTs at the same time.  
    The backgrounds are atmospheric neutrinos ($\nu_{\rm atm}$, purple) and, in seawater, \Kforty\ decays (orange), which light only one or a few PMTs each.
  }
  \label{fig:sketch}
\end{figure}


Nucleon and di-nucleon decays into visible final states deposit between a few hundred MeV and about $\lesssim 2$~GeV.
These searches are led by large underground tanks of water or liquid scintillator, which combine many nucleons with low backgrounds and dense instrumentation.
\SK, a 50~kton water-Cherenkov detector in Japan~\cite{Super-Kamiokande:2002weg}, currently constrains the lifetime of the proton via $p \to e^+ \pi^0$ to above $2.4 \times 10^{34}\yr$~\cite{Super-Kamiokande:2020wjk}.
It has also set limits on many other nucleon and dinucleon channels in the range $\mathcal{O}(10^{32 - 34} \yr)$\cite{Super-Kamiokande:2017gev, Super-Kamiokande:2014otb, Super-Kamiokande:2020tor, Super-Kamiokande:2022egr, Super-Kamiokande:2024qbv, Super-Kamiokande:2025ibz, Super-Kamiokande:2025lxa, Super-Kamiokande:2026yep, Super-Kamiokande:2026ykn, Super-Kamiokande:2015jbb}.
Hyper-Kamiokande~\cite{Hyper-Kamiokande:2018ofw} will improve these limits, as will the Deep Underground Neutrino Experiment (DUNE)~\cite{DUNE:2015lol} and the Jiangmen Underground Neutrino Observatory (JUNO) in channels that are hard for Cherenkov detectors, such as $p \to \bar\nu K^+$~\cite{JUNO:2022qgr}.
Each of these searches is exclusive because it targets a single final state. 
For $p \to e^+\pi^0$, for example, \SK requires two or three electron-like rings, a total momentum and invariant mass consistent with a proton at rest, and no tagged neutron~\cite{Super-Kamiokande:2020wjk}.  
These requirements reduce atmospheric-neutrino backgrounds to below one event in the full exposure.

SM extensions, however, may contain a large number of decay channels (see~\cite{Nath:2006ut,Babu:2013jba,Dev:2022jbf} for reviews and \cite{Rubakov:1982fp,Callan:1982au,McKeen:2020zni,Heeck:2020nbq,He:2021sbl,Heeck:2024jei,Fan:2024gzc} for more exotic modes).
If the decay is shared among many channels with small branching ratios, exclusive limits on the total rate weaken, but an inclusive limit may not~\cite{Broussard:2025opd, Heeck:2019kgr}. 
The decay can also produce new light particles~\cite{Davoudiasl:2013pda,Davoudiasl:2014gfa,Heeck:2019kgr,Domingo:2024qoj,Li:2024liy,Heeck:2025uwh, Fan:2025xhi}, or be induced by dark matter~\cite{Davoudiasl:2010am,Davoudiasl:2011fj,Huang:2013xfa,Jin:2018moh,Berger:2023ccd,Ema:2024wqr,Bell:2025uup}. 
The unknown masses of these particles make the visible energy a continuum rather than a discrete set.
Limits that are independent of the decay mode come from geochemistry and early underground detectors~\cite{EvansJr:1977zuj, Learned:1979gp}, and searches for invisible decay modes from scintillator~\cite{Bernabei:2000xp, Borexino:2003igu, KamLAND:2005pen,JUNO:2024pur} and water-Cherenkov detectors~\cite{SNO:2003lol, SNO:2018ydj, SNO:2022trz}, but these limits are much weaker than exclusive ones.

Neutrino telescopes are by far the largest neutrino detectors, instrumenting megatons to gigatons of water or ice, up to $10^5$ times the mass of \SK.
IceCube instruments a cubic kilometer of South Pole ice~\cite{IceCube:2016zyt,IceCube:2008qbc}, with the denser DeepCore~\cite{IceCube:2011ucd} and Upgrade~\cite{Ishihara:2019aao, IceCube:2021eij} arrays at its center.
The two KM3NeT detectors, ORCA (dense, $\sim$7~Mton, modules $10$ to $20$~m apart) and ARCA (sparse, $\sim\!1$~km$^3$, 40 to 90~m apart) are under construction in the Mediterranean Sea~\cite{KM3Net:2016zxf, KM3NeT:2024ecf,KM3NeT:2025npi}, and Baikal-GVD is operating in Lake Baikal~\cite{Baikal-GVD:2022fis,Malyshkin:2023qnc,Baikal-GVD:2023beh}.
Future telescopes include IceCube-Gen2~\cite{IceCube:2019pna, IceCube-Gen2:2020qha}, P-ONE in the Pacific Ocean~\cite{P-ONE:2020ljt, STRAW:2018osc,Holzapfel:2023wzv}, and TRIDENT in the South China Sea~\cite{TRIDENT:2022hql}.
Nevertheless, they are not expected to be sensitive to nucleon decay for a few reasons.
First, their optical modules are sparse, typically tens of meters apart, so
a decay that deposits $\sim$1~GeV of energy usually produces light on only one of them, which makes it difficult to trigger on.
Second, in seawater, radioactive \Kforty decays light each individual module at kilohertz rates~\cite{KM3NeT:2014wix}, many orders of magnitude above the rate of nucleon decays that current limits allow.  
Recent developments address these first two challenges.
Optical modules with multiple photomultipliers (PMTs) are now the new standard in neutrino telescopes~\cite{KM3NeT:2022pnv, KM3NeT:2024ecf,IceCube:2021eij,IceCube-Gen2:2023ycx, Gousy-Leblanc:2025lhr}, so a single module can detect light from a GeV event across multiple PMTs simultaneously.
In addition, a better estimate of the background is possible thanks to the KM3NeT measurement of the rate of such multi-PMT, single-module detection of \Kforty decays~\cite{KM3NeT:2014wix, KM3NeT:2015qpx, KM3NeT:2019jfa}.
As we show below, a decay within a few meters of such a module reaches more of its PMTs than \Kforty, enabling the use of \textit{a single module as an independent detector}.
Reconstructing tracks and showers requires light on multiple modules, setting a threshold of typically a few GeV~\cite{IceCube:2011ucd,KM3Net:2016zxf}.
For detectors with the spacing of KM3NeT and IceCube, we in general cannot reconstruct the final state, and search instead for any decay that produces enough light via inclusive searches. 

In this article, we propose and perform a first sensitivity study of such inclusive searches with neutrino telescopes. 
We evaluate detectors in seawater and ice, outlining the physics potential and key experimental challenges.
Below, we give an overview, estimate the potential of KM3NeT as a prototypical example with a semi-analytical approach, to later present our full simulation and results. 
Further details are included in the Appendix.

\newsection{Overview}
\Cref{fig:sketch} sketches a nucleon decay near one multi-PMT module.  
The charged particles from a nucleon decay can emit Cherenkov light, whose intensity falls $1/r^2$, so that only decays within a few meters of any given module produce a large signal, with neighboring modules detecting no light.
In seawater, coincident \Kforty decays reach two or more PMTs from the closest module hundreds of times per second, but rarely more than a few PMTs.
Requiring coincident detection across multiple PMTs of one module effectively removes these.  
The largest background then becomes atmospheric neutrinos that interact close to a module.
This rate can be predicted~\cite{Honda:2015fha} and directly measured elsewhere~\cite{Super-Kamiokande:2015qek}.
Without reconstruction, this background becomes indistinguishable from the signal, and the limit grows only as the square root of the exposure.
An inclusive search therefore benefits more from target mass, which neutrino telescopes have in abundance, than from precise reconstruction. 
Its limits are weaker than an exclusive limit on any one channel, but have a broader coverage of the new physics landscape, including signals beyond nucleon decays.

\begin{figure}[tb]
  \centering
  \includegraphics[width=\columnwidth]{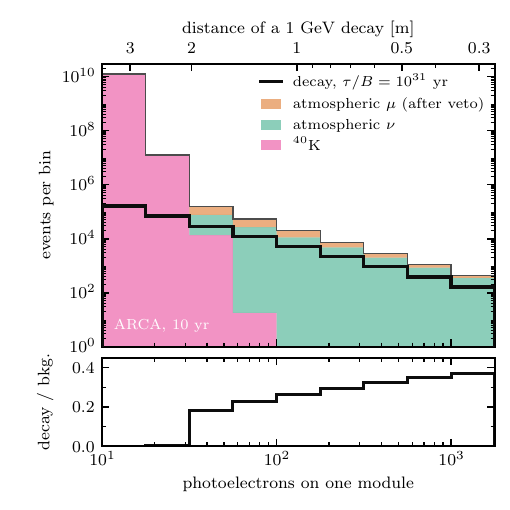}
  \caption{%
    Events per bin in ARCA in ten years compared to the number of photoelectrons on one module, in four bins per decade, using the semi-analytical model in the text.
    Stacked from the bottom are \Kforty~\cite{KM3NeT:2014wix, KM3NeT:2019jfa}, a free proton decay with $\tauB = 10^{31}\yr$, atmospheric neutrinos, and atmospheric muons that pass the veto.
    The top axis gives the distance at which such decay produces this light.
    }
  \label{fig:analytic}
\end{figure}

\newsection{Semi-Analytical Approach}
Before presenting the full simulation, we discuss a proof-of-principle calculation of the signal, background, and resulting sensitivities.
By treating every decay as an isotropic electromagnetic shower, we estimate the light that a single decay produces on one module and how bright it must be to be separated from \Kforty.

Consider an electromagnetic shower with kinetic energy $E$ in water or ice. 
The charged particles of the shower have a total track length of about $X_0 E/E_c$, with radiation length $X_0$ and critical energy $E_c$~\cite{Rossi:1952kt}.
Each centimeter of track produces a fixed number of Cherenkov photons~\cite{Frank:1937fk}.  
Between 290 and 700~nm, the shower emits about
\begin{equation}
  N_\gamma \simeq 2 \times 10^5 \left( \frac{E}{\rm GeV} \right)
  \label{eq:ngamma}
\end{equation}
photons.  
Absorption lengths in seawater and ice are tens of meters or longer~\cite{ANTARES:2004kfl, Riccobene:2006qy, IceCube:2013llx,
Bailly:2021dxn}, so absorption is negligible over a few meters.
Therefore, the number of photoelectrons a module at distance $r$ collects is
\begin{equation}
  \mu(r) = \frac{N_\gamma\, \eta A}{4\pi r^2} 
  \simeq 130 \left( \frac{E}{\rm GeV} \right)
  \left( \frac{1\m}{r} \right)^2,
  \label{eq:mu}
\end{equation}
where $\eta A$ is the detection efficiency times the cross sectional area of a KM3NeT module~\cite{KM3NeT:2022pnv, KM3NeT:2018nwm}.
This is enough light to reach most of the PMTs on the side of the module that faces the decay.

The sensitivity is set by the fluctuations of the background, so a decay must be bright enough to outshine coincident \Kforty decays.
KM3NeT has measured the rate at which \Kforty reaches $k$ PMTs of one module at the same time, which falls by about a factor of eight per PMT and is measured for up to seven triggered PMTs~\cite{KM3NeT:2014wix, KM3NeT:2015qpx,KM3NeT:2019jfa}.
Extrapolating this trend, which we argue is a conservative procedure (see \citeEM), and the \Kforty rate drops below that of atmospheric neutrinos for $k^* \simeq 13$ PMTs.

\Cref{fig:analytic} shows the resulting events for ten years of ARCA operation.
Below the photoelectrons threshold, \Kforty outnumbers everything else by many orders of magnitude.
Above it, atmospheric neutrinos and the atmospheric muons that pass the veto dominate, with a total of $2.4 \times 10^5$ events.
A free proton decay with $\tauB = 10^{31}\yr$, close to the best existing inclusive limit~\cite{Cherry:1981uq, ParticleDataGroup:2024cfk}, would be observable as a total of $5 \times 10^4$ events, which is a hundred times the background uncertainty.

\Cref{eq:mu} determines the largest distance at which a decay produces at least $\mu^*$ photoelectrons on the module,
\begin{equation}
  r^* = \sqrt{\frac{N_\gamma\, \eta A}{4\pi \mu^*}}
  \simeq 2\m \left( \frac{E}{\rm GeV} \right)^{1/2}.
  \label{eq:rstar}
\end{equation}
Without \Kforty, as in ice, the threshold is set by the noise of the module itself, namely the dark counts of its PMTs and the radioactivity in its glass, which is much lower, so $r^*$ can be larger  (see \cref{tab:inputs}).

Adding each module independently, the total sensitive volume is about $V = N_{\rm mod} (4\pi/3) r^{*3}$.  
The background comes from atmospheric neutrinos that interact close to the modules, at a rate that is measured by, for example, \SK~\cite{Super-Kamiokande:2017yvm}.  
Because the background spans a wide range of energies, $\Nb$ scales with the number of modules but does not depend on the energy of the signal.
The 90\% confidence-level limit then scales as~\cite{Feldman:1997qc}
\begin{equation}
  \frac{\tau}{B} \simeq \frac{n_p\, V\, T}{1.6\sqrt{\Nb}}
  \propto \sqrt{N_{\rm mod}} \left( \frac{E}{\rm GeV} \right)^{3/2}
  \left( \mu^* \right)^{-3/4},
  \label{eq:tau}
\end{equation}
where $n_p$ is the number of protons per unit volume. 
For ARCA at 1~GeV, it gives $\tauB \simeq 9 \times 10^{32}\yr$.
With the muons that pass the veto, as in \cref{fig:analytic}, this becomes $6 \times 10^{32}\yr$.
Although each module reaches only about two meters, at 1~GeV the 4140 modules of ARCA add up to about 160~kton of water, seven times the fiducial mass of \SK, and the 2070 modules of ORCA to about 80~kton.
We use ARCA as the estimation baseline, because ORCA benefits from the multi-module approach discussed later.

\Cref{eq:tau} shows that the limit i) grows as $\sqrt{N_{\rm mod}}$, because signal and background both scale with the number of modules, ii) grows as $E^{3/2}$, because more energetic decays are visible from farther away, iii) depends on the minimum photoelectron required $\mu^*$, set by \Kforty in seawater. 

\begin{figure*}[tb]
  \centering
  \includegraphics[width=\textwidth]{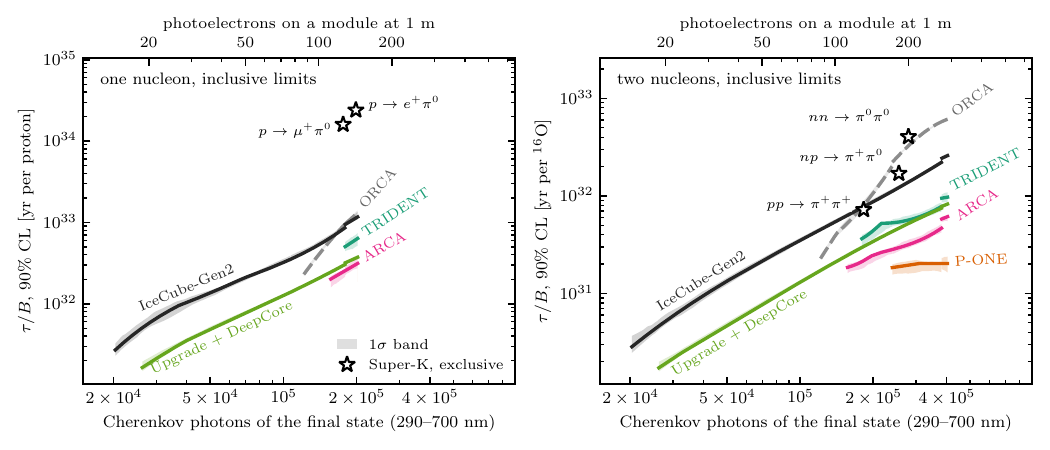}
  \caption{%
    Projected inclusive 90\% confidence-level sensitivities for nucleon (\textit{left}, per proton) and dinucleon (\textit{right}, per $^{16}$O nucleus) decay after ten years, against the number of Cherenkov photons of the final state ($2 \times 10^5$ photons correspond to a 1~GeV electromagnetic shower).  
    Each curve is the weakest of the electromagnetic, hadronic, and muon classes, and ends where the decay can no longer provide the energy.  
    Lines include flux, cross-section, and light-yield uncertainties, and the atmospheric muon veto efficiency.
    Shaded bands show the 68\% uncertainty from the Monte-Carlo statistics.
    The top axis gives the photoelectrons on a KM3NeT module 1~m from the decay using \cref{eq:mu}.  
    Stars show the measured exclusive \SK limits~\cite{Super-Kamiokande:2020wjk,Super-Kamiokande:2015jbb} at the median photon count of the final state of each channel, including nuclear effects.  
    P-ONE has no single nucleon-decay curve because too few of our simulated decays pass its selection to set a reliable limit.
  }
  \label{fig:sensitivity}
\end{figure*}

\newsection{Simulation of Signal and Background}
We simulate the KM3NeT detectors in the Mediterranean Sea, ORCA with one building block of 2070 modules and ARCA with two, every module carrying 31 three-inch PMTs~\cite{KM3Net:2016zxf, KM3NeT:2022pnv} (see \citeEM for the simulated geometries).
We use the open-source Prometheus framework~\cite{Lazar:2023rol}, with the HKKM atmospheric-neutrino flux~\cite{Honda:2015fha} and interactions from GENIE~\cite{Andreopoulos:2009rq}. We also include an overall 20\% normalization and a $\pm 0.1$ spectral index uncertainty on the atmospheric flux. Additionally, we include 15\% quasi-elastic, 20\% resonant (single-pion production), and 25\% deep-inelastic uncertainties on the cross sections.
Finally, Prometheus uses an outdated ORCA model that uses a 14 m spacing between strings instead of the current $\sim 20\;\mathrm{m}$ spacing of the actual geometry~\cite{KM3Net:2016zxf}.

We propagate muons with PROPOSAL~\cite{Dunsch:2018nsc} and photons with Prometheus with a model trained on the measured optical properties of Mediterranean seawater~\cite{ANTARES:2004kfl,Riccobene:2006qy}.  
We add to each module the measured \Kforty noise of KM3NeT~\cite{KM3NeT:2019jfa,KM3NeT:2022pnv}, both single hits and coincidences.  
We generate a million atmospheric-neutrino events in the full volume and a million signal events constrained to 9~m of the modules.

To keep the search inclusive, we do not assume a final state, and instead simulate single particles of three response classes: electromagnetic showers (electrons and $\pi^0$ decays), hadronic showers (charged pions), and muon tracks. 
Each particle carries a fraction of the nucleon mass as kinetic energy, from 2\% to the full mass.
The inclusive limit for a given number of photons is taken to be the weakest of the three classes, usually hadronic showers.
Additional particles in a final state take up energy as rest mass, which moves it to fewer photons. 
At a fixed number of photons, several particles also spread their light over more directions, which shortens $r^*$ but lights more PMTs.

Our analysis uses the time over threshold (ToT) information recorded by a single module, namely how many of its PMTs detect light within 20~ns, how much light they collect, and the timing and spatial pattern of the hit PMTs, which separates GeV events, such as nucleon decays and atmospheric-neutrino interactions, from \Kforty.  
To be conservative, we do not reconstruct the direction, spatial profile, or energy of the final state, and do not perform any form of particle identification.

In ORCA, whose modules are close together, we add a second channel that performs a template fit using at least eight modules, comparing signal with atmospheric neutrinos and \Kforty. We also scale the ORCA results to its 2070-module design by running small-scale tests using the sparser design. We find that this reduces the sensitivity by $\sim50\%$ for the single-nucleon channel and $\sim 80\%$ for the dinucleon channel.
It also includes uncertainties on the flux, the cross sections, the light yield, and the \Kforty rate, and the statistics of the simulated background.
This channel is only sensitive to the brightest decays, but it rejects more background, strengthening the sensitivity.

For the other detectors, we reuse the simulated ARCA events and keep only the hits on the PMTs carried by each module.
We use their absorption lengths~\cite{TRIDENT:2022hql, Bailly:2021dxn, IceCube:2013llx, Ackermann:2006pva} and detector layouts~\cite{Gousy-Leblanc:2025lhr, IceCube:2024oek, IceCube-Gen2:2023rji,
Avrorin:2016lxq, IceCube:2010dpc}.
In ice, we replace \Kforty by the measured noise of the modules~\cite{IceCube:2016zyt,IceCube:2021eij}.
Because the signal of a decay within a few meters of a module depends mostly on the number of PMTs and the noise of the module, this captures the main differences between the detectors.

\begin{figure}[tb]
  \centering
  \includegraphics[width=\columnwidth]{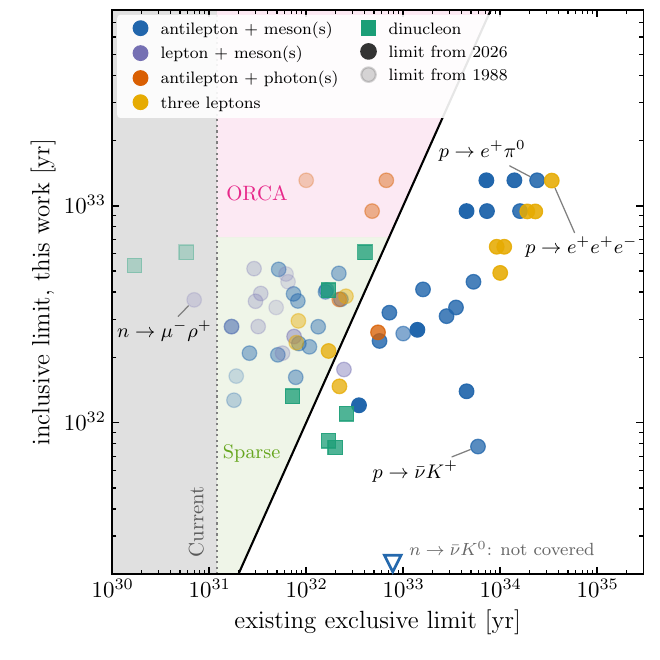}
  \caption{%
    Our projected inclusive sensitivities in the best-case detector after ten years, compared with existing exclusive limits~\cite{ParticleDataGroup:2024cfk, Super-Kamiokande:2025ibz, Super-Kamiokande:2025lxa, Super-Kamiokande:2026yep} for the nucleon and dinucleon decay modes, each evaluated at the respective photon count of a free nucleon at rest.
    The symbol fill color becomes fainter with the age of the limit.
    Above the black solid diagonal line, the inclusive limit is stronger, set by ORCA (pink) or by the sparse detectors (green).
    The gray band lies below the best existing inclusive limit~\cite{Cherry:1981uq, ParticleDataGroup:2024cfk}.
    }
  \label{fig:coverage}
\end{figure}

\newsection{Sensitivity to Nucleon Decay}
\Cref{fig:sensitivity} shows how the sensitivities depend on the light emitted by the final state, measured by the number of Cherenkov photons $N_\gamma$ of \cref{eq:ngamma} (see \citeEM for the conversion to kinetic energy).
When the Cherenkov-radiating particles carry nearly all of the energy of the nucleon, about $2 \times 10^5$ photons (or 140 photoelectrons on a module at 1~m), the sensitivities on the nucleon lifetime, counting only protons for concreteness, are $\tauB \simeq 1.3 \times 10^{33}\yr$ for ORCA, $1.1 \times 10^{33}\yr$ for IceCube-Gen2, and $6 \times 10^{32}\yr$ for TRIDENT, including the cost of vetoing atmospheric muons discussed below. 
Note that, while Trident's volume is larger than IceCube-Gen2's, the lack of \Kforty decay means the latter can still outperform it in these low-energy searches.
The other detectors reach sensitivities up to an order of magnitude weaker.
The finite size of the simulated samples corresponds to an uncertainty of 2-20\%  on the sensitivities (shaded bands in \cref{fig:sensitivity}).
Overall, the simulated sensitivities agree with the estimate of \cref{eq:tau} to within a factor of about two (see \citeEM).

\Cref{fig:coverage} shows our main result: the projected inclusive sensitivities compared with the existing exclusive limits of each nucleon and dinucleon decay mode.
For nucleon decay, they lie about an order of magnitude below the exclusive \SK limits on $p \to e^+\pi^0$ and $p \to \mu^+\pi^0$~\cite{Super-Kamiokande:2020wjk}, but above the exclusive limits of 38 of the 68 nucleon and dinucleon decay modes listed by the PDG~\cite{ParticleDataGroup:2024cfk}, most of which were set more than 25 years ago. These include all but one mode with a lepton instead of an antilepton, such as $n \to \mu^-\rho^+$ (by a factor of 50), and most modes with several mesons, such as $n \to e^+\pi^-\pi^0$ (by a factor of 10).
For $p \to e^+X$ ($p \to \mu^+X$) with an invisible particle $X$, IceCube-Gen2 reaches $3\times 10^{32}\yr$ ($2\times 10^{32}\yr$), below the \SK limits of $1.7 \times 10^{33}$ ($6 \times 10^{32}\yr$)~\cite{Super-Kamiokande:2015pys,Super-Kamiokande:2026ykn}. Those assume a massless $X$, whereas the inclusive limits also hold for a massive one, for example $1 \times 10^{32}\yr$ for $p \to e^+X$ with $m_X = 700$~MeV.
For dinucleon decay, at the photon counts of $pp \to \pi^+\pi^+$, $np \to
\pi^+\pi^0$, and $nn \to \pi^0\pi^0$, the projected ORCA sensitivies are
comparable to the measured exclusive \SK limits~\cite{Super-Kamiokande:2015jbb},
and exceed them by a factor of 1.5 for $np \to \pi^+\pi^0$.  
In \cref{fig:sensitivity}, we place each channel at the median photon count of its final state, including the
nuclear effects of GENIE~\cite{Andreopoulos:2009rq}, which move it to lower
photon counts by up to 30\%.

The medium used by the telescope is extremely important because it changes the amount of \Kforty decays, thereby setting the energy threshold for our method.
In seawater, the inclusive limit has a threshold of $1.5 \times 10^5$ photons, below which fainter hadronic final states cannot be separated from \Kforty. 
Without \Kforty, the ice detectors extend their sensitivities down to final states of about 100~MeV, as expected from their lower thresholds $\mu^*$.

\newsection{Discussion}
Reaching these sensitivities will require dedicated but realistic work.  
First, atmospheric muons must be rejected.
A muon that passes within about two meters of a module is as bright there as a decay, at any energy.  Unlike a decay, it enters from outside and lights other modules along its path, which can veto it, as in the IceCube searches for events that start inside the detector~\cite{IceCube:2011ucd, IceCube:2013low}.  
In ORCA, the neighboring modules veto these muons at a cost of a few percent of the signal.  In sparser arrays, a muon can pass far from all other modules, and its faint light there competes with \Kforty.  
These arrays need an outer layer of strings and a veto that tests whether the hits and the silence of the other modules fit a muon track.  
We estimate that this weakens the sensitivities by about a factor of two in seawater and by about 10\% in ice, and \cref{fig:sensitivity} includes it.  
Second, nuclear effects, such as de-excitation, Fermi motion, and final-state interactions~\cite{Ejiri:1993rh, Yamazaki:1999gz, Salcedo:1987md}, must be modeled, because pion absorption in the nucleus reduces the light of some final states.  
Third, the ice detectors need a model of the refrozen ice in the drill holes~\cite{Rongen:2016sbk, IceCube:2023ahv} and a measurement of the correlated noise from radioactivity in the glass of their
modules~\cite{IceCube:2011cwc, LozanoMariscal:2021the}.  
Fourth, the detectors must trigger on single-module flashes, which triggers designed for multi-module events may discard. These additional efforts establish the basis of our setup and assumptions.

Our analysis is deliberately simple, and future experimental work can potentially bring significant improvements.
Recording the full pulse of PMTs will facilitate the separation of \Kforty photons, and a single-module search can be combined with the reconstruction of the full detector.    
In the near term, ORCA and ARCA could measure the \Kforty coincidence rate beyond seven PMTs with existing data, which directly tests the threshold that sets the reach in seawater.

\newsection{Conclusions}
We have shown that neutrino telescopes with multi-PMT modules have the potential to set inclusive limits on nucleon and dinucleon decay.  
With ten years of data, ORCA and IceCube-Gen2 have a sensitivity to nucleon decay at $10^{33}\yr$, and TRIDENT at $6 \times 10^{32}\yr$, for any final state that produces enough light.
For dinucleon decay into pions, our projected sensitivity is comparable to the present exclusive limits.  
The ice detectors extend them to final states of about 100~MeV thanks to the lack of \Kforty decays.
These searches have different media, detector configurations, systematics, and backgrounds from those of Hyper-Kamiokande, DUNE, and JUNO, so potential signals can be tested by complementary methods.

Realizing this potential is challenging but, as we argued here, within reach of the new technology in neutrino telescopes.  
To go beyond the proof of concept presented here, future work will be needed on muon vetoes, single-module triggers, nuclear effects, the optics close to the modules, and the correlated noise of modules in ice.
By covering the wealth of decay channels and rare-event signals that the inclusive search approach presented here does, neutrino telescopes may very well open a new frontier in the search for physics beyond the Standard Model.

\begin{acknowledgments}
We are grateful for helpful discussions with  Spencer Axani, John Beacom, Nicole Bell, Lu Lu, Josh Peterson, Mary Hall Reno, and Tianlu Yuan on background estimation and detector physics. 
SMB acknowledges in-kind access to OpenAI models through the ChatGPT for Academic Researchers program.
This work was produced by Fermi Forward Discovery Group, LLC under
Contract No.~89243024CSC000002 with the U.S. Department of Energy, Office
of Science, Office of High Energy Physics.  Publisher acknowledges the
U.S. Government license to provide public access under the
\href{https://www.energy.gov/doe-public-access-plan}{DOE Public Access Plan}.
The authors made use of agentic AI tools in the development of the software presented here, for visualizing results, and for editorial assistance in revising the paper. The authors have carefully verified all work and stand by what is presented.
\end{acknowledgments}

\newsection{Data and Code Availability}
Prometheus is available at
\url{https://github.com/Harvard-Neutrino/prometheus}.  The analysis scripts
that produce the figures are available from the authors upon request.
\appendix
\section*{End Matter}
\label{app:appendix}

\begin{figure*}[tb]
  \centering
  \includegraphics[width=\textwidth]{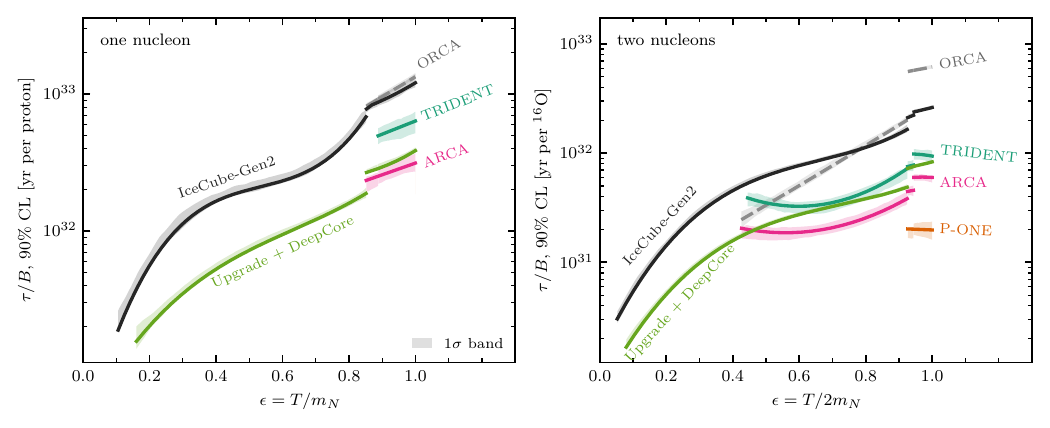}
  \caption{%
    Projected inclusive 90\% confidence-level limits as in
    \cref{fig:sensitivity}, depending on the fraction $\epsilon$ of the
    parent mass carried as kinetic energy by the Cherenkov-radiating
    particle.  
    Each curve is the weakest of the three response classes at
    that $\epsilon$.  
    Above the steps at $\epsilon \sim 0.9$ only electromagnetic bounds apply.
  }
  \label{fig:eps}
\end{figure*}

Following the order of calls to the \citeEM in the main text, here we provide additional details that are helpful for reproducing our results, but which are not essential for the main arguments.

\newsubsection{Inputs of the Estimate}
In the main text, we estimated the limit
with \crefrange{eq:ngamma}{eq:tau}.  
\cref{eq:ngamma}
uses $X_0 = 36\,$cm and $E_c = 78\mev$, so that the track length is
$461\,{\rm cm}\,(E/{\rm GeV})$, and $dN/dx = 2\pi\alpha (1 - 1/n^2)
(1/\lambda_1 - 1/\lambda_2) = 405$ photons per centimeter.  A KM3NeT module detects 6\% of the photons incident on its glass sphere, which is a combination of the photocathode coverage (28\%), the quantum efficiency (25\%), and transmission probability (85\%). This leads to $\eta A \simeq 9 \times 10^{-3}\,{\rm m}^2$.  
For the \Kforty coincidences, we adopt $800$, $60$, $7$, $0.8$, $0.1$, and $0.02\Hz$ per module for $k = 2$ to $k=7$ PMTs.  
These are about twice the background-subtracted values of
Ref.~\cite{KM3NeT:2015qpx}, which is conservative.  
Beyond seven PMTs, we extrapolate with a factor of 1/8 per PMT.  
This is also conservative because a single \Kforty decay produces at most a few photoelectrons in the water, and up to about 20 on one to three PMTs when it decays in the glass.
Therefore, reaching more PMTs requires increasingly larger number of rare multi-coincident \Kforty decays. 

The atmospheric-neutrino rate is $\Gamma_{\rm atm} \simeq 130\kt^{-1}\yr^{-1}$~\cite{Super-Kamiokande:2017yvm}.
More energetic background events are visible from farther away, so we integrate \cref{eq:rstar} over an $E^{-2}$ spectrum from 0.1 to 10~GeV, which gives $\Nb \simeq 1.2 \times 10^5$ events in ten years for
ARCA.
With $N_{\rm mod} = 4140$ and $T = 10\yr$, the allowed rate is then $\sim\!10^{-7}\Hz$ per module, which gives $k^* \simeq 13$.  
We use $n_p = 3.3 \times 10^{32}$ protons per kiloton.

For the multi-module channel of ORCA, whose simulated modules are $9\m$
apart vertically, the same estimate uses the instrumented volume of $7
\times 10^6\m^3$, a reconstruction efficiency of $\sim$20\%, and
$\sim$$5 \times 10^5$ background events in the energy window of the
signal.  This gives $\tauB \simeq 4 \times 10^{33}\yr$, compared with $2 \times
10^{33}\yr$ simulated.

\newsubsection{Simulation and Fit Details}
We simulate ORCA with 150 strings of
22 modules, 14~m apart (3300 modules), and ARCA as one building block of 115 strings of 18 modules.  
Single particles at a fixed energy are generated uniformly within 9~m of the modules (ORCA: within its instrumented volume), with 2000 events per line and 20\,000 events for the lines at 0.94 and 1.88~GeV.  
The atmospheric background combines 200\,000 events generated within 9~m of the ARCA modules with a million events generated in the full volume.  
Each module records ToT.

On the module with the most PMTs hit at the same time, we calculate the summed time over threshold, which measures the number of photoelectrons.
We then use a likelihood ratio that compares a point source close to the module with \Kforty noise, using the orientation, hit time, and pulse width of each PMT.
The fit uses 24 logarithmic bins in summed time over threshold from 40 to 1000~ns plus an overflow bin.

The nuisance parameters are the flux normalization (20\%)~\cite{Barr:2006it, Evans:2016obt}, the spectral index (0.1), the up-down asymmetry of the flux (10\%), the quasi-elastic, resonant, and
deep-inelastic cross sections (15, 20, and 25\%)~\cite{Formaggio:2012cpf, NuSTEC:2017hzk, GENIE:2021npt,GENIE:2021zuu}, the light yield (3\%), and the \Kforty rate (a factor of ten), plus one parameter per bin for the statistics of the simulated background~\cite{Barlow:1993dm}.

\newsubsection{Atmospheric Muons}
A muon near minimum ionization emits about 400
Cherenkov photons per centimeter, and gives the threshold $\mu^*$ on a module that it passes within 1.8~m.  At the depth of ARCA, about $2 \times
10^6$ muons pass this close to each module in ten years, compared to about 30 atmospheric-neutrino events, so a veto must reject all but about
$10^{-5}$ of them.  

We estimate this with a toy model of the muon flux at depth, line-source light that includes the average radiative losses, and binomial hits on the PMTs.  
A veto that requires a coincidence on one neighboring module removes from 80 to 90\% of the muons~\cite{Cao:2026mtn}, which is enough for supernova burst neutrinos but not for the long-exposure rare events discussed here.
In ORCA, a muon close to a module produces coincidences on neighboring modules between at least 9 and at most 20~m away, and requiring two of them within 100~m vetoes nearly all muons, while random \Kforty coincidences veto from 2 to 8\% of the decays.

In sparser arrays, a muon can pass more than $\sim$30~m from every other module and leave only single photons there.  Even a perfect veto that sees every photon then lets about $10^5$ muons through at the edge of ARCA.  
Removing the outer ring of strings and a top layer of the same thickness solves this, and the perfect veto then weakens the sensitivities by about $30\%$ for ARCA, TRIDENT, and IceCube-Gen2, mostly because of the lost volume.  
A realistic veto must not be fooled by \Kforty.  
We scan track hypotheses through the selected module, compare the hits and the silence of the other modules with each track, and set the threshold so that 5\% of the decays are vetoed.  
This weakens the sensitivities by about $50\%$ for ARCA andTRIDENT, but only $10\%$ for IceCube-Gen2, where no outer ring is needed.
We apply these reduction factors in \cref{fig:sensitivity}.  
We scale P-ONE as ARCA, and the IceCube-Upgrade with DeepCore as IceCube-Gen2.  
A similar strategy applies to neutrino-induced muons.

\begin{table}[b]
  \caption{Detector inputs, with the number of modules $N_{\rm mod}$, the
    PMTs per module, the noise rate per PMT, the absorption length near
    450~nm, the volume $V$ within 9~m of the modules (for ORCA, the
    instrumented volume), and the threshold $\mu^*$ of the estimate in
    photoelectrons.}
  \label{tab:inputs}
  \centering
  \begin{ruledtabular}
  \begin{tabular}{lrrrrrr}
    Detector & $N_{\rm mod}$ & PMTs & Noise & $\lambda_{\rm abs}$ & $V$ [m$^3$] & $\mu^*$ \\
    \hline
    ORCA$^c$    & 2070   & 31 & 7~kHz$^a$  & 63~m   & $6.8\times10^6$ & 30 \\
    ARCA$^d$    & 4140   & 31 & 7~kHz$^a$  & 63~m   & $1.2\times10^7$ & 30 \\
    TRIDENT     & 24\,220 & 31 & 7~kHz$^a$ & 27~m   & $6.8\times10^7$ & 30 \\
    P-ONE       & 1400   & 16 & 7~kHz$^a$  & 28~m   & $4.0\times10^6$ & 15 \\
    \hline
    \multicolumn{7}{c}{ IceCube Configurations}
    \\
    DeepCore    & 480    & 1  & 800~Hz     & $>$100~m & $8.6\times10^5$ & 3 \\
    Upgrade     & 644    & 24 & 200~Hz$^b$ & $>$100~m & $5.1\times10^5$ & 14 \\
    Gen2 strings & 9760  & 16 & 200~Hz$^b$ & $>$100~m & $2.9\times10^7$ & 9 \\
  \end{tabular}
  \end{ruledtabular}
  \raggedright
  \footnotesize{$^a$Single hits from \Kforty and dark counts, plus the
  \Kforty coincidences of \cref{fig:analytic}.
  $^b$Plus correlated glass noise at 1\% of the \Kforty coincidences, with
  a factor-of-ten prior in the fit.
  $^c$Design, simulated with 3300 modules in $7.3\times10^6\m^3$.
  $^d$Two building blocks simulated as one.}
\end{table}

\newsubsection{Detector Inputs}
\Cref{tab:inputs} lists the inputs of each
detector.  P-ONE, the IceCube Upgrade, and the new IceCube-Gen2 strings keep 16, 24, and 16 of the 31 PMTs of the simulated module, and IceCube DeepCore keeps one large down-facing PMT. IceCube-Gen2 combines IceCube, DeepCore, the Upgrade, and the new strings, correcting for overlapping volumes accross modules. In ice, we do not lower the photon yield for absorption, which is conservative, because ice absorbs less than the seawater of our photon model. For TRIDENT, the \Kforty activity measured at its site~\cite{Cao:2026mtn} is close to that of KM3NeT, so we use the KM3NeT rates.  
Modules with a single large PMT require a hit on a neighboring module on the same string, at 7~m for IceCube DeepCore. The simulated background events of each detector are the ARCA backgrounds scaled by its volume.

\newsubsection{Converting Photon Counts to Energy}
In the main text, we showed the limits depending on the number of Cherenkov photons of the final state.
Many models instead specify the kinetic energy $T$ of the Cherenkov-radiating particle, or the fraction $\epsilon = T/m_N$ (nucleon decay) or $\epsilon = T/2m_N$ (dinucleon decay).
The photon yield of each response class is well described by
\begin{equation}
  N_\gamma \simeq 2.15 \times 10^5\, \kappa_c \left( \frac{T - T_c}{\rm GeV} \right),
  \label{eq:kappa}
\end{equation}
with $(\kappa_e, T_e) = (1.00, 0)$ for electromagnetic showers, $(\kappa_\mu, T_\mu) = (0.98, 105~{\rm MeV})$ for muons, and $(\kappa_\pi, T_\pi) = (0.64, 140~{\rm MeV})$ for charged pions.
The offset $T_c$ accounts for the Cherenkov threshold, at kinetic energies of 54 and 71~MeV for muons and charged pions in water, and for the light yield, which rises only gradually above it.
For muons, we obtain $\kappa_\mu$ and $T_\mu$ from the Cherenkov light of a stopping muon, and for charged pions we scale $T_\mu$ by the ratio of the masses.

At a given $\epsilon$, pions are the faintest final state, and the limits rise with $N_\gamma$.
A simple limit depending on $\epsilon$ therefore follows from \cref{fig:sensitivity} as
\begin{equation}
  \frac{\tau}{B}(\epsilon) \simeq \frac{\tau}{B}\Big|_{N_\gamma}
  \quad
  \label{eq:convert-limit}
\end{equation}
with
\begin{equation}
  N_\gamma = 2.15 \times 10^5\, \kappa_{\rm min} \left( \frac{n\, \epsilon\, m_N - T_{\rm min}}{\rm GeV} \right),
  \label{eq:convert}
\end{equation}
where $n = 1$ for nucleon and $n = 2$ for dinucleon decay.
While a charged pion can carry the energy, $\epsilon \leq 0.85$ ($n = 1$) or $\epsilon \leq 0.93$ ($n = 2$), $(\kappa_{\rm min}, T_{\rm min}) = (\kappa_\pi, T_\pi)$, and above $(\kappa_\mu, T_\mu)$.
Here, $T$ is the kinetic energy of the particle as it leaves the nucleus.
For a bound nucleon, Fermi motion, nuclear binding, and the final-state interactions of hadrons in oxygen, such as pion absorption, scattering, and charge exchange, shift and broaden $T$ and can remove a particle from the final state~\cite{Ejiri:1993rh, Yamazaki:1999gz, Salcedo:1987md, Yan:2026dyp}.
A model that predicts $\epsilon$ for a free nucleon should include these effects before using \cref{eq:convert}, as we do with GENIE for the stars in \cref{fig:sensitivity}.

\Cref{fig:eps} shows the full limits depending on $\epsilon$.
Below $\epsilon \simeq 0.85$, the hadronic class usually sets the limit, because pions are faint and hard to separate from atmospheric neutrinos.
Above the kinematic maximum for a charged pion, $\epsilon_{\max} = 1 - m_\pi/m_N$, the limit is set by the muon class and then by the electromagnetic class.
Compared with \cref{fig:eps}, \cref{eq:convert} has a median ratio of 0.86, two thirds of the points lie between 0.59 and 1.01, and no point deviates by more than a factor of two.
For neutron decay, the limits per proton scale by 8/10, the ratio of neutrons to protons in water.

A final state with several particles beams the light of each particle into its own Cherenkov cone.
At the same total light, we find that this reduces the sensitive volume by $30\%$ for $p \to e^+\pi^0$, $p \to \mu^+\pi^0$, and the dinucleon decays into pions, and leaves $p \to \bar\nu\pi^+$ unchanged.
We do not apply these factors, because light from several directions also reaches more PMTs of the module.
For the comparison with the exclusive limits in \cref{fig:coverage}, we use the median photon count of each final state for a nucleon at rest without nuclear effects, and take the best sensitivity of all detectors considered at that count.
The mode $n \to \bar\nu K^0$ is not covered, as we do not include kaon decays.

\bibliography{proton_decay}

@article{ANTARES:2004kfl,
    author = "Aguilar, J. A. and others",
    collaboration = "ANTARES",
    title = "{Transmission of light in deep sea water at the site of the ANTARES Neutrino Telescope}",
    eprint = "astro-ph/0412126",
    archivePrefix = "arXiv",
    reportNumber = "DAPNIA-04-90",
    doi = "10.1016/j.astropartphys.2004.11.006",
    journal = "Astropart. Phys.",
    volume = "23",
    pages = "131--155",
    year = "2005"
}

@article{IceCube:2016zyt,
  author        = {Aartsen, M.~G. and others},
  collaboration = {IceCube},
  title         = {{The IceCube Neutrino Observatory: Instrumentation and Online Systems}},
  journal       = {JINST},
  volume        = {12},
  year          = {2017},
  pages         = {P03012},
  doi           = {10.1088/1748-0221/12/03/P03012},
  eprint        = {1612.05093},
  archivePrefix = {arXiv}
}

@misc{Hyper-Kamiokande:2018ofw,
  author    = {Abe, K. and others},
  collaboration = {Hyper-Kamiokande},
  title     = {{Hyper-Kamiokande Design Report}},
  year      = {2018},
  eprint    = {1805.04163},
  archivePrefix = {arXiv},
  primaryClass = {physics.ins-det}
}

@article{Ackermann:2006pva,
    author = "Ackermann, M. and others",
    title = "{Optical properties of deep glacial ice at the South Pole}",
    doi = "10.1029/2005JD006687",
    journal = "J. Geophys. Res.",
    volume = "111",
    number = "D13",
    pages = "D13203",
    year = "2006"
}

@article{KM3Net:2016zxf,
  author        = {Adrian-Martinez, S. and others},
  collaboration = {KM3NeT},
  title         = {{Letter of intent for KM3NeT 2.0}},
  journal       = {J. Phys. G},
  volume        = {43},
  year          = {2016},
  pages         = {084001},
  doi           = {10.1088/0954-3899/43/8/084001},
  eprint        = {1601.07459},
  archivePrefix = {arXiv}
}

@article{Andreopoulos:2009rq,
  author    = {Andreopoulos, C. and others},
  title     = {{The GENIE Neutrino Monte Carlo Generator}},
  journal   = {Nucl. Instrum. Meth. A},
  volume    = {614},
  year      = {2010},
  pages     = {87--104},
  doi       = {10.1016/j.nima.2009.12.009},
  eprint    = {0905.2517},
  archivePrefix = {arXiv}
}

@article{Arnold:2012sd,
    author = "Arnold, Jonathan M. and Fornal, Bartosz and Wise, Mark B.",
    title = "{Simplified models with baryon number violation but no proton decay}",
    eprint = "1212.4556",
    archivePrefix = "arXiv",
    primaryClass = "hep-ph",
    reportNumber = "CALT-68-2898",
    doi = "10.1103/PhysRevD.87.075004",
    journal = "Phys. Rev. D",
    volume = "87",
    pages = "075004",
    year = "2013"
}

@article{Avrorin:2016lxq,
    author = "Avrorin, A. D. and others",
    title = "{The optical module of Baikal-GVD}",
    doi = "10.1134/S1547477116060029",
    journal = "Phys. Part. Nucl. Lett.",
    volume = "13",
    number = "6",
    pages = "737--746",
    year = "2016"
}

@article{Babu:2006xc,
    author = "Babu, K. S. and Mohapatra, R. N. and Nasri, S.",
    title = "{Post-Sphaleron Baryogenesis}",
    eprint = "hep-ph/0606144",
    archivePrefix = "arXiv",
    reportNumber = "UMD-PP-06-004, OSU-HEP-06-02",
    doi = "10.1103/PhysRevLett.97.131301",
    journal = "Phys. Rev. Lett.",
    volume = "97",
    pages = "131301",
    year = "2006"
}

@inproceedings{Babu:2013jba,
    author = "Babu, K. S. and others",
    title = "{Working Group Report: Baryon Number Violation}",
    booktitle = "{Snowmass 2013}: {Snowmass on the Mississippi}",
    eprint = "1311.5285",
    archivePrefix = "arXiv",
    primaryClass = "hep-ph",
    reportNumber = "FERMILAB-CONF-14-261-T",
    month = "11",
    year = "2013"
}

@article{Baikal-GVD:2022fis,
  author    = {Allakhverdyan, V.~A. and others},
  collaboration = {Baikal-GVD},
  title     = {{Diffuse neutrino flux measurements with the Baikal-GVD neutrino telescope}},
  journal   = {Phys. Rev. D},
  volume    = {107},
  year      = {2023},
  pages     = {042005},
  doi       = {10.1103/PhysRevD.107.042005},
  eprint    = {2211.09447},
  archivePrefix = {arXiv}
}

@article{Baikal-GVD:2023beh,
    author = "Aynutdinov, V. M. and others",
    collaboration = "Baikal-GVD",
    title = "{Large neutrino telescope Baikal-GVD: recent status}",
    eprint = "2309.16310",
    archivePrefix = "arXiv",
    primaryClass = "astro-ph.HE",
    doi = "10.22323/1.444.0976",
    journal = "PoS",
    volume = "ICRC2023",
    pages = "976",
    year = "2023"
}

@article{Bailly:2021dxn,
    author = "Bailly, Nicolai and others",
    title = "{Two-year optical site characterization for the Pacific Ocean Neutrino Experiment (P-ONE) in the Cascadia Basin}",
    eprint = "2108.04961",
    archivePrefix = "arXiv",
    primaryClass = "astro-ph.IM",
    doi = "10.1140/epjc/s10052-021-09872-5",
    journal = "Eur. Phys. J. C",
    volume = "81",
    number = "12",
    pages = "1071",
    year = "2021"
}

@article{Barlow:1993dm,
  author    = {Barlow, R.~J. and Beeston, C.},
  title     = {{Fitting using finite Monte Carlo samples}},
  journal   = {Comput. Phys. Commun.},
  volume    = {77},
  year      = {1993},
  pages     = {219--228},
  doi       = {10.1016/0010-4655(93)90005-W}
}

@article{Barr:2006it,
    author = "Barr, G. D. and Gaisser, T. K. and Robbins, S. and Stanev, Todor",
    title = "{Uncertainties in Atmospheric Neutrino Fluxes}",
    eprint = "astro-ph/0611266",
    archivePrefix = "arXiv",
    doi = "10.1103/PhysRevD.74.094009",
    journal = "Phys. Rev. D",
    volume = "74",
    pages = "094009",
    year = "2006"
}

@article{Bernabei:2000xp,
    author = "Bernabei, R. and others",
    title = "{Search for the nucleon and di-nucleon decay into invisible channels}",
    doi = "10.1016/S0370-2693(00)01112-6",
    journal = "Phys. Lett. B",
    volume = "493",
    pages = "12--18",
    year = "2000"
}

@article{Borexino:2003igu,
    author = "Back, H. O. and others",
    collaboration = "Borexino",
    title = "{New limits on nucleon decays into invisible channels with the BOREXINO counting test facility}",
    eprint = "hep-ex/0302002",
    archivePrefix = "arXiv",
    doi = "10.1016/S0370-2693(03)00636-1",
    journal = "Phys. Lett. B",
    volume = "563",
    pages = "23--34",
    year = "2003"
}

@article{Canetti:2012zc,
    author = "Canetti, Laurent and Drewes, Marco and Shaposhnikov, Mikhail",
    title = "{Matter and Antimatter in the Universe}",
    eprint = "1204.4186",
    archivePrefix = "arXiv",
    primaryClass = "hep-ph",
    reportNumber = "TTK-12-04",
    doi = "10.1088/1367-2630/14/9/095012",
    journal = "New J. Phys.",
    volume = "14",
    pages = "095012",
    year = "2012"
}

@misc{DUNE:2015lol,
    author = "Acciarri, R. and others",
    collaboration = "DUNE",
    title = "{Long-Baseline Neutrino Facility (LBNF) and Deep Underground Neutrino Experiment (DUNE)}: {Conceptual Design Report, Volume 2: The Physics Program for DUNE at LBNF}",
    eprint = "1512.06148",
    archivePrefix = "arXiv",
    primaryClass = "physics.ins-det",
    reportNumber = "FERMILAB-DESIGN-2016-02",
    month = "12",
    year = "2015"
}

@article{Dev:2022jbf,
  author    = {Dev, P.~S.~B. and others},
  title     = {{Searches for baryon number violation in neutrino experiments: a white paper}},
  journal   = {J. Phys. G},
  volume    = {51},
  year      = {2024},
  pages     = {033001},
  doi       = {10.1088/1361-6471/ad1658},
  eprint    = {2203.08771},
  archivePrefix = {arXiv}
}

@article{Dine:2003ax,
    author = "Dine, Michael and Kusenko, Alexander",
    title = "{The Origin of the matter - antimatter asymmetry}",
    eprint = "hep-ph/0303065",
    archivePrefix = "arXiv",
    reportNumber = "SCIPP-2003-08, UCLA-03-TEP-08",
    doi = "10.1103/RevModPhys.76.1",
    journal = "Rev. Mod. Phys.",
    volume = "76",
    pages = "1",
    year = "2003"
}

@article{Ejiri:1993rh,
    author = "Ejiri, H.",
    title = "{Nuclear deexcitations of nucleon holes associated with nucleon decays in nuclei}",
    doi = "10.1103/PhysRevC.48.1442",
    journal = "Phys. Rev. C",
    volume = "48",
    pages = "1442--1444",
    year = "1993"
}

@article{Evans:2016obt,
    author = {Evans, Justin and Gamez, Diego Garcia and Porzio, Salvatore Davide and S{\"o}ldner-Rembold, Stefan and Wren, Steven},
    title = "{Uncertainties in Atmospheric Muon-Neutrino Fluxes Arising from Cosmic-Ray Primaries}",
    eprint = "1612.03219",
    archivePrefix = "arXiv",
    primaryClass = "astro-ph.HE",
    doi = "10.1103/PhysRevD.95.023012",
    journal = "Phys. Rev. D",
    volume = "95",
    number = "2",
    pages = "023012",
    year = "2017"
}

@article{EvansJr:1977zuj,
    author = "Evans Jr., John C. and Steinberg, Richard I.",
    title = "{Nucleon Stability: A Geochemical Test Independent of Decay Mode}",
    doi = "10.1126/science.197.4307.989",
    journal = "Science",
    volume = "197",
    pages = "989--991",
    year = "1977"
}

@article{Formaggio:2012cpf,
    author = "Formaggio, J. A. and Zeller, G. P.",
    title = "{From eV to EeV: Neutrino Cross Sections Across Energy Scales}",
    eprint = "1305.7513",
    archivePrefix = "arXiv",
    primaryClass = "hep-ex",
    reportNumber = "FERMILAB-PUB-12-785-E",
    doi = "10.1103/RevModPhys.84.1307",
    journal = "Rev. Mod. Phys.",
    volume = "84",
    pages = "1307--1341",
    year = "2012"
}

@article{Frank:1937fk,
  author    = {Frank, I.~M. and Tamm, I.~E.},
  title     = {{Coherent visible radiation of fast electrons passing through matter}},
  journal   = {Dokl. Akad. Nauk SSSR},
  volume    = {14},
  year      = {1937},
  pages     = {109--114}
}

@article{GENIE:2021npt,
    author = "Alvarez-Ruso, Luis and others",
    collaboration = "GENIE",
    title = "{Recent highlights from GENIE v3}",
    eprint = "2106.09381",
    archivePrefix = "arXiv",
    primaryClass = "hep-ph",
    reportNumber = "FERMILAB-PUB-21-266-SCD-T",
    doi = "10.1140/epjs/s11734-021-00295-7",
    journal = "Eur. Phys. J. ST",
    volume = "230",
    number = "24",
    pages = "4449--4467",
    year = "2021"
}

@article{GENIE:2021zuu,
    author = "Tena-Vidal, J{\'u}lia and others",
    collaboration = "GENIE",
    title = "{Neutrino-nucleon cross-section model tuning in GENIE v3}",
    eprint = "2104.09179",
    archivePrefix = "arXiv",
    primaryClass = "hep-ph",
    reportNumber = "FERMILAB-PUB-20-531-SCD-T",
    doi = "10.1103/PhysRevD.104.072009",
    journal = "Phys. Rev. D",
    volume = "104",
    number = "7",
    pages = "072009",
    year = "2021"
}

@article{Gardner:2018azu,
    author = "Gardner, Susan and Yan, Xinshuai",
    title = "{Processes that break baryon number by two units and the Majorana nature of the neutrino}",
    eprint = "1808.05288",
    archivePrefix = "arXiv",
    primaryClass = "hep-ph",
    doi = "10.1016/j.physletb.2019.01.054",
    journal = "Phys. Lett. B",
    volume = "790",
    pages = "421--426",
    year = "2019"
}

@article{Georgi:1974sy,
  author    = {Georgi, H. and Glashow, S.~L.},
  title     = {{Unity of All Elementary Particle Forces}},
  journal   = {Phys. Rev. Lett.},
  volume    = {32},
  year      = {1974},
  pages     = {438--441},
  doi       = {10.1103/PhysRevLett.32.438}
}

@article{Gousy-Leblanc:2025lhr,
    author = {Gousy-Leblanc, Vincent and Pflanz, Josef and Lagunas-Gualda, Cristina and Ginzkey, Lea and N{\"u}hrenb{\"o}rger, Ben and Spannfellner, Christian and Winter, Laura},
    collaboration = "P-ONE",
    title = "{Development and testing of the optical module for the P-ONE experiment}",
    doi = "10.22323/1.501.1047",
    journal = "PoS",
    volume = "ICRC2025",
    pages = "1047",
    year = "2025"
}

@article{Super-Kamiokande:2015jbb,
  author    = {Gustafson, J. and others},
  collaboration = {Super-Kamiokande},
  title     = {{Search for dinucleon decay into pions at Super-Kamiokande}},
  journal   = {Phys. Rev. D},
  volume    = {91},
  year      = {2015},
  pages     = {072009},
  doi       = {10.1103/PhysRevD.91.072009},
  eprint    = {1504.01041},
  archivePrefix = {arXiv}
}

@article{Holzapfel:2023wzv,
    author = "Holzapfel, K. and others",
    title = "{STRAW-b (STRings for Absorption length in Water-b): the second pathfinder mission for the Pacific Ocean Neutrino Experiment}",
    eprint = "2310.16714",
    archivePrefix = "arXiv",
    primaryClass = "astro-ph.IM",
    doi = "10.1088/1748-0221/19/05/P05072",
    journal = "JINST",
    volume = "19",
    number = "05",
    pages = "P05072",
    year = "2024"
}

@article{Honda:2015fha,
  author    = {Honda, M. and Sajjad Athar, M. and Kajita, T. and Kasahara, K. and Midorikawa, S.},
  title     = {{Atmospheric neutrino flux calculation using the NRLMSISE-00 atmospheric model}},
  journal   = {Phys. Rev. D},
  volume    = {92},
  year      = {2015},
  pages     = {023004},
  doi       = {10.1103/PhysRevD.92.023004},
  eprint    = {1502.03916},
  archivePrefix = {arXiv}
}

@article{IceCube-Gen2:2020qha,
  author    = {Aartsen, M.~G. and others},
  collaboration = {IceCube-Gen2},
  title     = {{IceCube-Gen2: the window to the extreme Universe}},
  journal   = {J. Phys. G},
  volume    = {48},
  year      = {2021},
  pages     = {060501},
  doi       = {10.1088/1361-6471/abbd48},
  eprint    = {2008.04323},
  archivePrefix = {arXiv}
}

@article{IceCube-Gen2:2023rji,
    author = "Griffin, Sean and others",
    collaboration = "IceCube-Gen2",
    title = "{Electronics Design of the IceCube-Gen2 Optical Module Prototype}",
    eprint = "2308.02771",
    archivePrefix = "arXiv",
    primaryClass = "astro-ph.IM",
    reportNumber = "PoS-ICRC2023-1039",
    doi = "10.22323/1.444.1039",
    journal = "PoS",
    volume = "ICRC2023",
    pages = "1039",
    year = "2023"
}

@article{IceCube-Gen2:2023ycx,
    author = "Makino, Yuya and others",
    collaboration = "IceCube-Gen2",
    title = "{Mechanical design of the optical modules intended for IceCube-Gen2}",
    eprint = "2308.09786",
    archivePrefix = "arXiv",
    primaryClass = "astro-ph.IM",
    reportNumber = "PoS-ICRC2023-979",
    doi = "10.22323/1.444.0979",
    journal = "PoS",
    volume = "ICRC2023",
    pages = "979",
    year = "2023"
}

@article{IceCube:2008qbc,
    author = "Abbasi, R. and others",
    collaboration = "IceCube",
    title = "{The IceCube Data Acquisition System: Signal Capture, Digitization, and Timestamping}",
    eprint = "0810.4930",
    archivePrefix = "arXiv",
    primaryClass = "physics.ins-det",
    doi = "10.1016/j.nima.2009.01.001",
    journal = "Nucl. Instrum. Meth. A",
    volume = "601",
    pages = "294--316",
    year = "2009"
}

@article{IceCube:2010dpc,
    author = "Abbasi, R. and others",
    collaboration = "IceCube",
    title = "{Calibration and Characterization of the IceCube Photomultiplier Tube}",
    eprint = "1002.2442",
    archivePrefix = "arXiv",
    primaryClass = "astro-ph.IM",
    doi = "10.1016/j.nima.2010.03.102",
    journal = "Nucl. Instrum. Meth. A",
    volume = "618",
    pages = "139--152",
    year = "2010"
}

@article{IceCube:2011cwc,
    author = "Abbasi, R. and others",
    collaboration = "IceCube",
    title = "{IceCube Sensitivity for Low-Energy Neutrinos from Nearby Supernovae}",
    eprint = "1108.0171",
    archivePrefix = "arXiv",
    primaryClass = "astro-ph.HE",
    doi = "10.1051/0004-6361/201117810e",
    journal = "Astron. Astrophys.",
    volume = "535",
    pages = "A109",
    year = "2011",
    note = "[Erratum: Astron.Astrophys. 563, C1 (2014)]"
}

@article{IceCube:2011ucd,
  author    = {Abbasi, R. and others},
  collaboration = {IceCube},
  title     = {{The Design and Performance of IceCube DeepCore}},
  journal   = {Astropart. Phys.},
  volume    = {35},
  year      = {2012},
  pages     = {615--624},
  doi       = {10.1016/j.astropartphys.2012.01.004},
  eprint    = {1109.6096},
  archivePrefix = {arXiv}
}

@article{IceCube:2013llx,
    author = "Aartsen, M. G. and others",
    collaboration = "IceCube",
    title = "{Measurement of South Pole ice transparency with the IceCube LED calibration system}",
    eprint = "1301.5361",
    archivePrefix = "arXiv",
    primaryClass = "astro-ph.IM",
    doi = "10.1016/j.nima.2013.01.054",
    journal = "Nucl. Instrum. Meth. A",
    volume = "711",
    pages = "73--89",
    year = "2013"
}

@misc{IceCube:2019pna,
    author = "Aartsen, M. G. and others",
    collaboration = "IceCube",
    title = "{Neutrino astronomy with the next generation IceCube Neutrino Observatory}",
    eprint = "1911.02561",
    archivePrefix = "arXiv",
    primaryClass = "astro-ph.HE",
    month = "11",
    year = "2019"
}

@article{IceCube:2021eij,
    author = "Abbasi, Rasha and others",
    collaboration = "IceCube",
    title = "{Design and performance of the multi-PMT optical module for IceCube Upgrade}",
    eprint = "2107.11383",
    archivePrefix = "arXiv",
    primaryClass = "astro-ph.IM",
    reportNumber = "PoS-ICRC2021-1070",
    doi = "10.22323/1.395.1070",
    journal = "PoS",
    volume = "ICRC2021",
    pages = "1070",
    year = "2021"
}

@article{IceCube:2023ahv,
    author = "Eller, Philipp and others",
    collaboration = "IceCube",
    title = "{A model independent parametrization of the optical properties of the refrozen IceCube drill holes}",
    eprint = "2307.15298",
    archivePrefix = "arXiv",
    primaryClass = "astro-ph.HE",
    reportNumber = "PoS-ICRC2023-1034",
    doi = "10.22323/1.444.1034",
    journal = "PoS",
    volume = "ICRC2023",
    pages = "1034",
    year = "2023"
}

@article{IceCube:2024oek,
    author = "Abbasi, R. and others",
    collaboration = "IceCube",
    title = "{Acceptance Tests of more than 10 000 Photomultiplier Tubes for the multi-PMT Digital Optical Modules of the IceCube Upgrade}",
    eprint = "2404.19589",
    archivePrefix = "arXiv",
    primaryClass = "astro-ph.IM",
    doi = "10.1088/1748-0221/19/07/P07038",
    journal = "JINST",
    volume = "19",
    number = "07",
    pages = "P07038",
    year = "2024"
}

@article{Ishihara:2019aao,
    author = "Ishihara, Aya",
    collaboration = "IceCube",
    title = "{The IceCube Upgrade - Design and Science Goals}",
    eprint = "1908.09441",
    archivePrefix = "arXiv",
    primaryClass = "astro-ph.HE",
    reportNumber = "PoS-ICRC2019-1031",
    doi = "10.22323/1.358.1031",
    journal = "PoS",
    volume = "ICRC2019",
    pages = "1031",
    year = "2021"
}

@article{JUNO:2024pur,
    author = "Abusleme, Angel and others",
    collaboration = "JUNO",
    title = "{JUNO sensitivity to invisible decay modes of neutrons}",
    eprint = "2405.17792",
    archivePrefix = "arXiv",
    primaryClass = "hep-ex",
    doi = "10.1140/epjc/s10052-024-13638-0",
    journal = "Eur. Phys. J. C",
    volume = "85",
    number = "1",
    pages = "5",
    year = "2025"
}

@article{KM3NeT:2014wix,
  author    = {Adri\'an-Mart\'inez, S. and others},
  collaboration = {KM3NeT},
  title     = {{Deep sea tests of a prototype of the KM3NeT digital optical module}},
  journal   = {Eur. Phys. J. C},
  volume    = {74},
  year      = {2014},
  pages     = {3056},
  doi       = {10.1140/epjc/s10052-014-3056-3},
  eprint    = {1405.0839},
  archivePrefix = {arXiv}
}

@article{KM3NeT:2015qpx,
    author = "Adri{\'a}n-Mart{\'\i}nez, S. and others",
    collaboration = "KM3NeT",
    title = "{The prototype detection unit of the KM3NeT detector}",
    eprint = "1510.01561",
    archivePrefix = "arXiv",
    primaryClass = "astro-ph.IM",
    doi = "10.1140/epjc/s10052-015-3868-9",
    journal = "Eur. Phys. J. C",
    volume = "76",
    number = "2",
    pages = "54",
    year = "2016"
}

@article{KM3NeT:2018nwm,
    author = "Aiello, S. and others",
    collaboration = "KM3NeT",
    title = "{Characterisation of the Hamamatsu photomultipliers for the KM3NeT Neutrino Telescope}",
    doi = "10.1088/1748-0221/13/05/P05035",
    journal = "JINST",
    volume = "13",
    number = "05",
    pages = "P05035",
    year = "2018"
}

@article{KM3NeT:2022pnv,
    author = "Aiello, S. and others",
    collaboration = "KM3NeT",
    title = "{The KM3NeT multi-PMT optical module}",
    eprint = "2203.10048",
    archivePrefix = "arXiv",
    primaryClass = "astro-ph.IM",
    doi = "10.1088/1748-0221/17/07/P07038",
    journal = "JINST",
    volume = "17",
    pages = "P07038",
    year = "2022"
}

@article{KM3NeT:2024ecf,
    author = "Aiello, S. and others",
    collaboration = "KM3NeT",
    title = "{Measurement of neutrino oscillation parameters with the first six detection units of KM3NeT/ORCA}",
    eprint = "2408.07015",
    archivePrefix = "arXiv",
    primaryClass = "hep-ex",
    doi = "10.1007/JHEP10(2024)206",
    journal = "JHEP",
    volume = "10",
    pages = "206",
    year = "2024",
    note = "[Addendum: JHEP 10, 041 (2025)]"
}

@article{KM3NeT:2025npi,
    author = "Aiello, S. and others",
    collaboration = "KM3NeT",
    title = "{Observation of an ultra-high-energy cosmic neutrino with KM3NeT}",
    doi = "10.1038/s41586-024-08543-1",
    journal = "Nature",
    volume = "638",
    number = "8050",
    pages = "376--382",
    year = "2025",
    note = "[Erratum: Nature 640, E3 (2025)]"
}

@article{KamLAND:2005pen,
    author = "Araki, T. and others",
    collaboration = "KamLAND",
    title = "{Search for the invisible decay of neutrons with KamLAND}",
    eprint = "hep-ex/0512059",
    archivePrefix = "arXiv",
    doi = "10.1103/PhysRevLett.96.101802",
    journal = "Phys. Rev. Lett.",
    volume = "96",
    pages = "101802",
    year = "2006"
}

@article{Kuzmin:1970nx,
    author = "Kuzmin, V. A.",
    title = "{CP-noninvariance and baryon asymmetry of the universe}",
    journal = "Pisma Zh. Eksp. Teor. Fiz.",
    volume = "12",
    number = "6",
    pages = "335--337",
    year = "1970"
}

@article{Langacker:1980js,
    author = "Langacker, Paul",
    title = "{Grand Unified Theories and Proton Decay}",
    reportNumber = "SLAC-PUB-2544",
    doi = "10.1016/0370-1573(81)90059-4",
    journal = "Phys. Rept.",
    volume = "72",
    pages = "185",
    year = "1981"
}

@article{Lazar:2023rol,
  author    = {Lazar, J. and Meighen-Berger, S. and Haack, C. and Kim, D. and Giner, S. and Arg\"uelles, C.~A.},
  title     = {{Prometheus: An open-source neutrino telescope simulation}},
  journal   = {Comput. Phys. Commun.},
  volume    = {304},
  year      = {2024},
  pages     = {109298},
  doi       = {10.1016/j.cpc.2024.109298},
  eprint    = {2304.14526},
  archivePrefix = {arXiv}
}

@article{Learned:1979gp,
    author = "Learned, J. and Reines, F. and Soni, A.",
    title = "{Limits on Nonconservation of Baryon Number}",
    reportNumber = "UCI-79-54",
    doi = "10.1103/PhysRevLett.43.907",
    journal = "Phys. Rev. Lett.",
    volume = "43",
    pages = "907",
    year = "1979",
    note = "[Erratum: Phys.Rev.Lett. 43, 1626 (1979)]"
}

@article{LozanoMariscal:2021the,
    author = "Lozano Mariscal, C. J. and Classen, L. and Unland Elorrieta, M. A. and Kappes, A.",
    title = "{Sensitivity of multi-PMT optical modules in Antarctic ice to supernova neutrinos of MeV energy}",
    eprint = "2106.14199",
    archivePrefix = "arXiv",
    primaryClass = "astro-ph.HE",
    doi = "10.1140/epjc/s10052-021-09809-y",
    journal = "Eur. Phys. J. C",
    volume = "81",
    number = "12",
    pages = "1058",
    year = "2021",
    note = "[Erratum: Eur.Phys.J.C 82, 660 (2022)]"
}

@article{Malyshkin:2023qnc,
    author = "Malyshkin, Yury",
    collaboration = "Baikal-GVD",
    title = "{Baikal-GVD neutrino telescope: Design reference 2022}",
    doi = "10.1016/j.nima.2023.168117",
    journal = "Nucl. Instrum. Meth. A",
    volume = "1050",
    pages = "168117",
    year = "2023"
}

@article{Mohapatra:1980qe,
    author = "Mohapatra, Rabindra N. and Marshak, R. E.",
    title = "{Local B-L Symmetry of Electroweak Interactions, Majorana Neutrinos and Neutron Oscillations}",
    reportNumber = "VPI-HEP-80/1",
    doi = "10.1103/PhysRevLett.44.1316",
    journal = "Phys. Rev. Lett.",
    volume = "44",
    pages = "1316--1319",
    year = "1980",
    note = "[Erratum: Phys.Rev.Lett. 44, 1643 (1980)]"
}

@article{Nath:2006ut,
  author    = {Nath, P. and Fileviez Perez, P.},
  title     = {{Proton stability in grand unified theories, in strings and in branes}},
  journal   = {Phys. Rept.},
  volume    = {441},
  year      = {2007},
  pages     = {191--317},
  doi       = {10.1016/j.physrep.2007.02.010},
  eprint    = {hep-ph/0601023},
  archivePrefix = {arXiv}
}

@article{NuSTEC:2017hzk,
    author = "Alvarez-Ruso, L. and others",
    collaboration = "NuSTEC",
    title = "{NuSTEC White Paper: Status and challenges of neutrino{\textendash}nucleus scattering}",
    eprint = "1706.03621",
    archivePrefix = "arXiv",
    primaryClass = "hep-ph",
    reportNumber = "FERMILAB-PUB-17-195-ND-T, INT-PUB-17-020",
    doi = "10.1016/j.ppnp.2018.01.006",
    journal = "Prog. Part. Nucl. Phys.",
    volume = "100",
    pages = "1--68",
    year = "2018"
}

@article{Pati:1974yy,
  author    = {Pati, J.~C. and Salam, A.},
  title     = {{Lepton Number as the Fourth Color}},
  journal   = {Phys. Rev. D},
  volume    = {10},
  year      = {1974},
  pages     = {275--289},
  doi       = {10.1103/PhysRevD.10.275}
}

@article{Phillips:2014fgb,
    author = "Phillips, II, D. G. and others",
    title = "{Neutron-Antineutron Oscillations: Theoretical Status and Experimental Prospects}",
    eprint = "1410.1100",
    archivePrefix = "arXiv",
    primaryClass = "hep-ex",
    reportNumber = "FERMILAB-PUB-14-263-T",
    doi = "10.1016/j.physrep.2015.11.001",
    journal = "Phys. Rept.",
    volume = "612",
    pages = "1--45",
    year = "2016"
}

@article{Riccobene:2006qy,
    author = "Riccobene, G. and Capone, A.",
    collaboration = "NEMO",
    title = "{Deep seawater inherent optical properties in the Southern Ionian Sea}",
    eprint = "astro-ph/0603701",
    archivePrefix = "arXiv",
    doi = "10.1016/j.astropartphys.2006.08.006",
    journal = "Astropart. Phys.",
    volume = "27",
    pages = "1--9",
    year = "2007"
}

@article{Riotto:1999yt,
    author = "Riotto, Antonio and Trodden, Mark",
    title = "{Recent progress in baryogenesis}",
    eprint = "hep-ph/9901362",
    archivePrefix = "arXiv",
    reportNumber = "CERN-TH-99-04, CWRU-P6-99",
    doi = "10.1146/annurev.nucl.49.1.35",
    journal = "Ann. Rev. Nucl. Part. Sci.",
    volume = "49",
    pages = "35--75",
    year = "1999"
}

@article{Rongen:2016sbk,
    author = "Rongen, Martin",
    editor = "Capone, A. and De Bonis, G. and Di Palma, I. and Perrina, C.",
    collaboration = "IceCube",
    title = "{Measuring the optical properties of IceCube drill holes}",
    doi = "10.1051/epjconf/201611606011",
    journal = "EPJ Web Conf.",
    volume = "116",
    pages = "06011",
    year = "2016"
}

@article{SNO:2003lol,
    author = "Ahmed, S. N. and others",
    collaboration = "SNO",
    title = "{Constraints on nucleon decay via 'invisible' modes from the Sudbury Neutrino Observatory}",
    eprint = "hep-ex/0310030",
    archivePrefix = "arXiv",
    doi = "10.1103/PhysRevLett.92.102004",
    journal = "Phys. Rev. Lett.",
    volume = "92",
    pages = "102004",
    year = "2004"
}

@article{SNO:2018ydj,
    author = "Anderson, M. and others",
    collaboration = "SNO+",
    title = "{Search for invisible modes of nucleon decay in water with the SNO+ detector}",
    eprint = "1812.05552",
    archivePrefix = "arXiv",
    primaryClass = "hep-ex",
    doi = "10.1103/PhysRevD.99.032008",
    journal = "Phys. Rev. D",
    volume = "99",
    number = "3",
    pages = "032008",
    year = "2019"
}

@article{SNO:2022trz,
    author = "Allega, A. and others",
    collaboration = "SNO+",
    title = "{Improved search for invisible modes of nucleon decay in water with the SNO+detector}",
    eprint = "2205.06400",
    archivePrefix = "arXiv",
    primaryClass = "hep-ex",
    doi = "10.1103/PhysRevD.105.112012",
    journal = "Phys. Rev. D",
    volume = "105",
    number = "11",
    pages = "112012",
    year = "2022"
}

@article{STRAW:2018osc,
    author = "Bedard, J. and others",
    collaboration = "STRAW",
    title = "{STRAW (STRings for Absorption length in Water): pathfinder for a neutrino telescope in the deep Pacific Ocean}",
    eprint = "1810.13265",
    archivePrefix = "arXiv",
    primaryClass = "astro-ph.IM",
    doi = "10.1088/1748-0221/14/02/P02013",
    journal = "JINST",
    volume = "14",
    number = "02",
    pages = "P02013",
    year = "2019"
}

@article{Sakharov:1967dj,
  author    = {Sakharov, A.~D.},
  title     = {{Violation of CP Invariance, C asymmetry, and baryon asymmetry of the universe}},
  journal   = {Pisma Zh. Eksp. Teor. Fiz.},
  volume    = {5},
  year      = {1967},
  pages     = {32--35},
  doi       = {10.1070/PU1991v034n05ABEH002497}
}

@article{Salcedo:1987md,
    author = "Salcedo, L. L. and Oset, E. and Vicente-Vacas, M. J. and Garcia-Recio, C.",
    title = "{Computer Simulation of Inclusive Pion Nuclear Reactions}",
    reportNumber = "Print-87-1084 (VALENCIA)",
    doi = "10.1016/0375-9474(88)90310-7",
    journal = "Nucl. Phys. A",
    volume = "484",
    pages = "557--592",
    year = "1988"
}

@article{Super-Kamiokande:2002weg,
    author = "Fukuda, Y. and others",
    collaboration = "Super-Kamiokande",
    title = "{The Super-Kamiokande detector}",
    doi = "10.1016/S0168-9002(03)00425-X",
    journal = "Nucl. Instrum. Meth. A",
    volume = "501",
    pages = "418--462",
    year = "2003"
}

@article{Super-Kamiokande:2014otb,
    author = "Abe, K. and others",
    collaboration = "Super-Kamiokande",
    title = "{Search for proton decay via $p\to\nu K^+$ using 260  kiloton{\textperiodcentered}year data of Super-Kamiokande}",
    eprint = "1408.1195",
    archivePrefix = "arXiv",
    primaryClass = "hep-ex",
    doi = "10.1103/PhysRevD.90.072005",
    journal = "Phys. Rev. D",
    volume = "90",
    number = "7",
    pages = "072005",
    year = "2014"
}

@article{Super-Kamiokande:2015pys,
    author = "Takhistov, V. and others",
    collaboration = "Super-Kamiokande",
    title = "{Search for Nucleon and Dinucleon Decays with an Invisible Particle and a Charged Lepton in the Final State at the Super-Kamiokande Experiment}",
    eprint = "1508.05530",
    archivePrefix = "arXiv",
    primaryClass = "hep-ex",
    doi = "10.1103/PhysRevLett.115.121803",
    journal = "Phys. Rev. Lett.",
    volume = "115",
    number = "12",
    pages = "121803",
    year = "2015"
}

@article{Super-Kamiokande:2017yvm,
  author    = {Abe, K. and others},
  collaboration = {Super-Kamiokande},
  title     = {{Atmospheric neutrino oscillation analysis with external constraints in Super-Kamiokande I-IV}},
  journal   = {Phys. Rev. D},
  volume    = {97},
  year      = {2018},
  pages     = {072001},
  doi       = {10.1103/PhysRevD.97.072001},
  eprint    = {1710.09126},
  archivePrefix = {arXiv}
}

@article{TRIDENT:2022hql,
    author = "Ye, Z. P. and others",
    collaboration = "TRIDENT",
    title = "{A multi-cubic-kilometre neutrino telescope in the western Pacific Ocean}",
    eprint = "2207.04519",
    archivePrefix = "arXiv",
    primaryClass = "astro-ph.HE",
    doi = "10.1038/s41550-023-02087-6",
    journal = "Nature Astron.",
    volume = "7",
    number = "12",
    pages = "1497--1505",
    year = "2023"
}

@article{Super-Kamiokande:2020wjk,
  author    = {Takenaka, A. and others},
  collaboration = {Super-Kamiokande},
  title     = {{Search for proton decay via $p \to e^+ \pi^0$ and $p \to \mu^+ \pi^0$ with an enlarged fiducial volume in Super-Kamiokande I-IV}},
  journal   = {Phys. Rev. D},
  volume    = {102},
  year      = {2020},
  pages     = {112011},
  doi       = {10.1103/PhysRevD.102.112011},
  eprint    = {2010.16098}
}

@article{Yamazaki:1999gz,
    author = "Yamazaki, Toshimitsu and Akaishi, Yoshinori",
    title = "{Nuclear medium effects on invariant mass spectra of hadrons decaying in nuclei}",
    reportNumber = "KEK-PREPRINT-98-212",
    doi = "10.1016/S0370-2693(99)00163-X",
    journal = "Phys. Lett. B",
    volume = "453",
    pages = "1--6",
    year = "2000"
}

@misc{Cao:2026mtn,
    author = "Cao, Ruike and others",
    title = "{Natural Chlorine Enhances Antineutrino Detection in the Deep Ocean}",
    eprint = "2610.30754",
    archivePrefix = "arXiv",
    primaryClass = "hep-ex",
    month = "10",
    year = "2026"
}

@article{Broussard:2025opd,
    author = "Broussard, Leah J. and others",
    title = "{Baryon number violation: from nuclear matrix elements to BSM physics}",
    eprint = "2504.16983",
    archivePrefix = "arXiv",
    primaryClass = "hep-ph",
    reportNumber = "INT-PUB-25-009, LA-UR-25-23551, PSI-PR-25-07, YITP-SB-2025-08, ZU-TH 23/25, FERMILAB-CONF-25-0265-T",
    doi = "10.1088/1361-6471/adf081",
    journal = "J. Phys. G",
    volume = "52",
    number = "8",
    pages = "083001",
    year = "2025"
}

@article{Super-Kamiokande:2015qek,
    author = "Richard, E. and others",
    collaboration = "Super-Kamiokande",
    title = "{Measurements of the atmospheric neutrino flux by Super-Kamiokande: energy spectra, geomagnetic effects, and solar modulation}",
    eprint = "1510.08127",
    archivePrefix = "arXiv",
    primaryClass = "hep-ex",
    doi = "10.1103/PhysRevD.94.052001",
    journal = "Phys. Rev. D",
    volume = "94",
    number = "5",
    pages = "052001",
    year = "2016"
}

@article{IceCube:2013low,
    author = "Aartsen, M. G. and others",
    collaboration = "IceCube",
    title = "{Evidence for High-Energy Extraterrestrial Neutrinos at the IceCube Detector}",
    eprint = "1311.5238",
    archivePrefix = "arXiv",
    primaryClass = "astro-ph.HE",
    doi = "10.1126/science.1242856",
    journal = "Science",
    volume = "342",
    pages = "1242856",
    year = "2013"
}

@article{P-ONE:2020ljt,
    author = "Agostini, Matteo and others",
    collaboration = "P-ONE",
    title = "{The Pacific Ocean Neutrino Experiment}",
    eprint = "2005.09493",
    archivePrefix = "arXiv",
    primaryClass = "astro-ph.HE",
    doi = "10.1038/s41550-020-1182-4",
    journal = "Nature Astron.",
    volume = "4",
    number = "10",
    pages = "913--915",
    year = "2020"
}

@article{Dunsch:2018nsc,
    author = "Dunsch, Mario and Soedingrekso, Jan and Sandrock, Alexander and Meier, Maximilian and Menne, Thorben and Rhode, Wolfgang",
    title = "{Recent Improvements for the Lepton Propagator PROPOSAL}",
    eprint = "1809.07740",
    archivePrefix = "arXiv",
    primaryClass = "hep-ph",
    doi = "10.1016/j.cpc.2019.03.021",
    journal = "Comput. Phys. Commun.",
    volume = "242",
    pages = "132--144",
    year = "2019"
}

@article{KM3NeT:2019jfa,
    author = "Ageron, M. and others",
    collaboration = "KM3NeT",
    title = "{Dependence of atmospheric muon flux on seawater depth measured with the first KM3NeT detection units: The KM3NeT Collaboration}",
    eprint = "1906.02704",
    archivePrefix = "arXiv",
    primaryClass = "physics.ins-det",
    doi = "10.1140/epjc/s10052-020-7629-z",
    journal = "Eur. Phys. J. C",
    volume = "80",
    number = "2",
    pages = "99",
    year = "2020"
}

@article{Feldman:1997qc,
    author = "Feldman, Gary J. and Cousins, Robert D.",
    title = "{A Unified approach to the classical statistical analysis of small signals}",
    eprint = "physics/9711021",
    archivePrefix = "arXiv",
    reportNumber = "HUTP-97-A096",
    doi = "10.1103/PhysRevD.57.3873",
    journal = "Phys. Rev. D",
    volume = "57",
    pages = "3873--3889",
    year = "1998"
}

@book{Rossi:1952kt,
    author = "Rossi, Bruno",
    title = "{High Energy Particles}",
    reportNumber = "OCLC-289682",
    publisher = "Prentice-Hall",
    address = "New York",
    year = "1952"
}

@article{Heeck:2019kgr,
    author = "Heeck, Julian and Takhistov, Volodymyr",
    title = "{Inclusive Nucleon Decay Searches as a Frontier of Baryon Number Violation}",
    eprint = "1910.07647",
    archivePrefix = "arXiv",
    primaryClass = "hep-ph",
    reportNumber = "UCI-TR-2019-24",
    doi = "10.1103/PhysRevD.101.015005",
    journal = "Phys. Rev. D",
    volume = "101",
    number = "1",
    pages = "015005",
    year = "2020"
}

@article{ParticleDataGroup:2024cfk,
    author = "Navas, S. and others",
    collaboration = "Particle Data Group",
    title = "{Review of particle physics}",
    doi = "10.1103/PhysRevD.110.030001",
    journal = "Phys. Rev. D",
    volume = "110",
    number = "3",
    pages = "030001",
    year = "2024"
}

@article{Wilczek:1979hc,
    author = "Wilczek, Frank and Zee, A.",
    title = "{Operator Analysis of Nucleon Decay}",
    reportNumber = "Print-79-0709 (PRINCETON)",
    doi = "10.1103/PhysRevLett.43.1571",
    journal = "Phys. Rev. Lett.",
    volume = "43",
    pages = "1571--1573",
    year = "1979"
}

@article{Kuzmin:1985mm,
    author = "Kuzmin, V. A. and Rubakov, V. A. and Shaposhnikov, M. E.",
    title = "{On the Anomalous Electroweak Baryon Number Nonconservation in the Early Universe}",
    reportNumber = "IC/85/8",
    doi = "10.1016/0370-2693(85)91028-7",
    journal = "Phys. Lett. B",
    volume = "155",
    pages = "36",
    year = "1985"
}

@article{Weinberg:1979sa,
    author = "Weinberg, Steven",
    title = "{Baryon and Lepton Nonconserving Processes}",
    reportNumber = "HUTP-79-A050",
    doi = "10.1103/PhysRevLett.43.1566",
    journal = "Phys. Rev. Lett.",
    volume = "43",
    pages = "1566--1570",
    year = "1979"
}

@article{Klinkhamer:1984di,
    author = "Klinkhamer, Frans R. and Manton, N. S.",
    title = "{A Saddle Point Solution in the Weinberg-Salam Theory}",
    reportNumber = "NSF-ITP-84-57",
    doi = "10.1103/PhysRevD.30.2212",
    journal = "Phys. Rev. D",
    volume = "30",
    pages = "2212",
    year = "1984"
}

@article{tHooft:1976rip,
    author = "'t Hooft, Gerard",
    title = "{Symmetry Breaking Through Bell-Jackiw Anomalies}",
    reportNumber = "PRINT-76-0254 (HARVARD)",
    doi = "10.1103/PhysRevLett.37.8",
    journal = "Phys. Rev. Lett.",
    volume = "37",
    pages = "8--11",
    year = "1976"
}

@article{Heeck:2025uwh,
    author = "Heeck, Julian and Shoemaker, Ian M.",
    title = "{Nucleon Decays into Light New Particles in Neutrino Detectors}",
    eprint = "2506.08090",
    archivePrefix = "arXiv",
    primaryClass = "hep-ph",
    doi = "10.1103/cxvm-p412",
    journal = "Phys. Rev. Lett.",
    volume = "135",
    number = "11",
    pages = "111804",
    year = "2025"
}

@article{Fan:2024gzc,
    author = "Fan, Wei-Qi and Liao, Yi and Ma, Xiao-Dong and Wang, Hao-Lin",
    title = "{Baryon number violating hydrogen decay}",
    eprint = "2412.20774",
    archivePrefix = "arXiv",
    primaryClass = "hep-ph",
    doi = "10.1016/j.physletb.2025.139335",
    journal = "Phys. Lett. B",
    volume = "862",
    pages = "139335",
    year = "2025"
}

@article{Li:2024liy,
    author = "Li, Tong and Schmidt, Michael A. and Yao, Chang-Yuan",
    title = "{Baryon-number-violating nucleon decays in ALP effective field theories}",
    eprint = "2406.11382",
    archivePrefix = "arXiv",
    primaryClass = "hep-ph",
    reportNumber = "CPPC-2024-05, DESY-24-082",
    doi = "10.1007/JHEP08(2024)221",
    journal = "JHEP",
    volume = "08",
    pages = "221",
    year = "2024"
}

@article{Heeck:2024jei,
    author = "Heeck, Julian and Watkins, Dima",
    title = "{Baryon number violation involving tau leptons}",
    eprint = "2405.18478",
    archivePrefix = "arXiv",
    primaryClass = "hep-ph",
    doi = "10.1007/JHEP07(2024)170",
    journal = "JHEP",
    volume = "07",
    pages = "170",
    year = "2024"
}

@article{He:2021sbl,
    author = "He, Xiao-Gang and Ma, Xiao-Dong",
    title = "{$\Delta B=2$ neutron decay into antiproton mode $n\to \bar pe^+\nu(\bar\nu)$}",
    eprint = "2101.01405",
    archivePrefix = "arXiv",
    primaryClass = "hep-ph",
    doi = "10.1016/j.physletb.2021.136298",
    journal = "Phys. Lett. B",
    volume = "817",
    pages = "136298",
    year = "2021"
}

@article{Heeck:2020nbq,
    author = "Heeck, Julian",
    title = "{Light particles with baryon and lepton numbers}",
    eprint = "2009.01256",
    archivePrefix = "arXiv",
    primaryClass = "hep-ph",
    doi = "10.1016/j.physletb.2020.136043",
    journal = "Phys. Lett. B",
    volume = "813",
    pages = "136043",
    year = "2021"
}

@article{Domingo:2024qoj,
    author = {Domingo, Florian and Dreiner, Herbi K. and K{\"o}hler, Dominik and Nangia, Saurabh and Shah, Apoorva},
    title = "{A novel proton decay signature at DUNE, JUNO, and Hyper-K}",
    eprint = "2403.18502",
    archivePrefix = "arXiv",
    primaryClass = "hep-ph",
    reportNumber = "BONN-TH-2024-08",
    doi = "10.1007/JHEP05(2024)258",
    journal = "JHEP",
    volume = "05",
    pages = "258",
    year = "2024"
}

@article{McKeen:2020zni,
    author = "McKeen, David and Pospelov, Maxim",
    title = "{How Long Does the Hydrogen Atom Live?}",
    eprint = "2003.02270",
    archivePrefix = "arXiv",
    primaryClass = "hep-ph",
    doi = "10.3390/universe9110473",
    journal = "Universe",
    volume = "9",
    number = "11",
    pages = "473",
    year = "2023"
}

@article{Jin:2018moh,
    author = "Jin, Mingjie and Gao, Yu",
    title = "{Nucleon - Light Dark Matter Annihilation through Baryon Number Violation}",
    eprint = "1808.10644",
    archivePrefix = "arXiv",
    primaryClass = "hep-ph",
    doi = "10.1103/PhysRevD.98.075026",
    journal = "Phys. Rev. D",
    volume = "98",
    number = "7",
    pages = "075026",
    year = "2018"
}

@article{Davoudiasl:2014gfa,
    author = "Davoudiasl, Hooman",
    title = "{Nucleon Decay into a Dark Sector}",
    eprint = "1409.4823",
    archivePrefix = "arXiv",
    primaryClass = "hep-ph",
    doi = "10.1103/PhysRevLett.114.051802",
    journal = "Phys. Rev. Lett.",
    volume = "114",
    number = "5",
    pages = "051802",
    year = "2015"
}

@article{Davoudiasl:2013pda,
    author = "Davoudiasl, Hooman",
    title = "{Gravitationally Induced Dark Matter Asymmetry and Dark Nucleon Decay}",
    eprint = "1308.3473",
    archivePrefix = "arXiv",
    primaryClass = "hep-ph",
    doi = "10.1103/PhysRevD.88.095004",
    journal = "Phys. Rev. D",
    volume = "88",
    pages = "095004",
    year = "2013"
}

@article{Bell:2025uup,
    author = "Bell, Nicole F. and Cox, Peter and Newstead, Jayden L. and Verde, Michael B. G.",
    title = "{Dark matter induced nucleon decay through the neutron portal}",
    eprint = "2511.18722",
    archivePrefix = "arXiv",
    primaryClass = "hep-ph",
    doi = "10.1103/8qfr-v4wx",
    journal = "Phys. Rev. D",
    volume = "113",
    number = "5",
    pages = "055033",
    year = "2026"
}

@article{Super-Kamiokande:2026ykn,
    author = "Liu, Y. M. and others",
    collaboration = "Super-Kamiokande",
    title = "{Search for proton decay into a single charged antilepton and a massless invisible particle using the full pure water data set of Super-Kamiokande}",
    eprint = "2608.30361",
    archivePrefix = "arXiv",
    primaryClass = "hep-ex",
    doi = "10.1103/rsr5-d3x2",
    journal = "Phys. Rev. D",
    volume = "114",
    number = "7",
    pages = "072005",
    year = "2026"
}

@article{Super-Kamiokande:2017gev,
    author = "Abe, K. and others",
    collaboration = "Super-Kamiokande",
    title = "{Search for nucleon decay into charged antilepton plus meson in 0.316 megaton$\cdot$years exposure of the Super-Kamiokande water Cherenkov detector}",
    eprint = "1705.07221",
    archivePrefix = "arXiv",
    primaryClass = "hep-ex",
    doi = "10.1103/PhysRevD.96.012003",
    journal = "Phys. Rev. D",
    volume = "96",
    number = "1",
    pages = "012003",
    year = "2017"
}

@article{Super-Kamiokande:2020tor,
    author = "Tanaka, M. and others",
    collaboration = "Super-Kamiokande",
    title = "{Search for proton decay into three charged leptons in 0.37 megaton-years exposure of the Super-Kamiokande}",
    eprint = "2001.08011",
    archivePrefix = "arXiv",
    primaryClass = "hep-ex",
    doi = "10.1103/PhysRevD.101.052011",
    journal = "Phys. Rev. D",
    volume = "101",
    number = "5",
    pages = "052011",
    year = "2020"
}

\end{document}